\documentclass[12pt,a4paper]{article}
\usepackage{amsmath, amssymb, amsthm}
\usepackage{mathtools}
\usepackage{mathrsfs}
\usepackage{geometry}
\usepackage{enumitem}
\usepackage{hyperref}
\usepackage{notations}
\usepackage{graphicx}
\usepackage{subcaption}
\usepackage{bbm}
\usepackage{csquotes}
\usepackage{authblk}
\numberwithin{equation}{section}

\usepackage[
backend=biber,
style=numeric,sorting=none,maxbibnames=99
]{biblatex}
\usepackage{color}
\theoremstyle{plain}
\newtheorem{remark}{Remark}
\newtheorem{definition}{Definition}
\newtheorem{proposition}{Proposition}
\newtheorem{theorem}{Theorem}
\ifcsname lemma\endcsname\else
\newtheorem{lemma}{Lemma}
\fi
\ifcsname corollary\endcsname\else
\newtheorem{corollary}{Corollary}
\fi
\usepackage{comment}
\newcommand{\N}{\mathbb{N}}
\usepackage{dsfont}
\title{Interpolation is all you need:\\[4pt]\large mean-field spin-glasses beyond convexity.}

\author{Francesco Camilli, Pierluigi Contucci, Emanuele Mingione}

\affil{Department of Mathematics, Alma Mater Studiorum -- Università di Bologna, Piazza di Porta San Donato 5, 40126 Bologna, Italy}

\begin{document}
\maketitle

\begin{center}
    \textit{Dedicated to Francesco Guerra and his legacy}
\end{center}

\vspace{2pt}

\begin{abstract}
We show that the pressure of mean-field multispecies spin glasses can be computed by interpolation alone, with no assumption of convexity on the covariance. The interacting system is compared with a one-body system carrying Guerra's hierarchical random field, along a path that is not prescribed in advance but adapts to the system through an ordinary differential equation. The remainder of the comparison, which has a sign only when the covariance is convex, is controlled in size: the overlaps concentrate once they are conditioned on the levels of the hierarchy, a property that follows from the Brascamp--Lieb inequality. For centered multispecies Ising models, convex or not, the limit of the pressure is given by a variational formula of inf--sup type, with a bound on the finite-size correction. The method extends to models in which the disorder has a multiscale structure and to the bipartite model with Ising and spherical spins.
\end{abstract}

\section{Introduction}\label{sec:intro}

The mean-field theory of spin glasses, born with the Sherrington--Kirkpatrick model \cite{SK75} and with Parisi's solution \cite{Par79,Par80}, entered the mathematical domain through two ideas. The first is stochastic stability \cite{AC98}, with the closely related Ghirlanda--Guerra identities \cite{GG98}: the invariance of the quenched state under a class of random perturbations constrains the joint law of the overlaps. The second is interpolation. Guerra and Toninelli used it to prove the existence of the thermodynamic limit \cite{GT02}, and Guerra to show that the Parisi functional bounds the pressure \cite{Gue03}. Built on these two ideas, the works of Talagrand \cite{Tal06} and of Panchenko \cite{PanchenkoUltrametricity13,Pan13}, the latter through the cavity representation of \cite{ASS03}, completed the proof of the Parisi formula.

Interpolation compares the interacting system with a one-body system in a random magnetic field, whose pressure can be computed. In Guerra's scheme this field has a hierarchical structure \cite{Gue03}, and the comparison model is the one from which the multiscale models later originated \cite{ContucciMingione2019}. The comparison is exact up to a remainder, and the method works when the remainder has a sign. This sign is not a general fact. It comes from the convexity of the covariance of the Hamiltonian as a function of the overlap, which holds on the whole range of the overlap for the Sherrington--Kirkpatrick model and for the $p$-spin models with even $p$. For odd $p$ the covariance is convex only for positive overlaps, and what is missing was supplied by Talagrand, who proved that the bound remains asymptotically true in that case \cite{Tal03}.

Multispecies models first appeared in the deterministic setting, as mean-field models of interacting populations \cite{CG07,GC08,FC11}, and have since become a field of their own. They describe systems in which the permutation symmetry among the spins holds only within groups. Their disordered version was introduced in \cite{BCMT15}, after the bipartite case of \cite{BGG11}, and includes Boltzmann machines \cite{ABCM20,ACM21}. Their covariance is a function of the vector of the overlaps of the species, and in general it is not convex. When it is, the elliptic case, the upper bound was obtained in \cite{BCMT15} and the matching lower bound by Panchenko \cite{Pan15}. The opposite case is the hyperbolic one, whose prototype is the bipartite model: the covariance is the product of the overlaps of the two species, the remainder has no sign, and interpolation in its classical form gives no bound. In that regime the rigorous results were limited to the annealed region and to replica symmetric bounds \cite{ABCM20,ACM21}, and to the exact solution on the Nishimori line \cite{ACCM21a,ACCM21b}, where the overlap concentrates.

The non-convex problem has been solved only recently, within the Hamilton--Jacobi approach introduced in \cite{Mou21,Mou23,CheMou23}. The limit of the pressure for centered Ising species was identified in \cite{CIM26}, and then for spherical species \cite{ChenMourratSpherical26}, in the presence of external fields \cite{BM26}, and for vector spins \cite{CHI26}. A key ingredient of the most recent among these works is a direct proof of the concentration of the overlap based on the Brascamp--Lieb inequality \cite{BL76}, introduced in this context in \cite{AL26} and developed in \cite{BM26}.

In this paper we show that, with this ingredient, the multispecies problem is solved by interpolation alone: the elliptic and the hyperbolic case are treated by the same argument. The proof stays within the framework created by Guerra: the interacting system is interpolated with a one-body system that carries his hierarchical random field, whose covariance is a path, one nondecreasing function for each species. Two features distinguish our scheme from standard interpolation.

The first is that the path is not fixed in advance. The idea of a path that adapts to the system is due to Barbier and Macris, who introduced the adaptive interpolation method for Bayesian inference \cite{BarbierMacris19}. Here the path evolves along the interpolation according to an ordinary differential equation, whose velocity is a function of suitable conditional means of the overlaps at the current time. For the upper bound the velocity is a secant of the covariance, taken between these means and a trial path; the resulting cancellation is exact and requires only that the covariance be monotone in each overlap, not that it be convex. For the lower bound the velocity is a regularized maximizer of the variational functional, and the argument is closed by the concavity of the one-body functional with respect to the path \cite{CIM26,Ho26}, a property known for centered Ising and spherical spins. 

The second ingredient is that the overlap synchronizes with the hierarchical fields \cite{EnglerKo26} thus yielding concentration of its means conditional on the level of the hierarchy with an explicit rate. Its proof follows the mechanism of \cite{AL26,BM26}, which we formulate through Gaussian recursions and Markov kernels on a finite hierarchy. When the concentration arguments employed here are not available, like in perceptron models,  it was shown in  \cite{CCGMUpperBounds26,CCMST26} that a secant velocity choice can still be made in presence of perturbations inducing Ghirlanda--Guerra identities, yielding the very same upper bound.

Our results are the following.
\begin{itemize}
\item For centered multispecies Ising models, with any covariance that is a power series with nonnegative coefficients, the limit of the pressure is given by a variational principle of inf--sup type, Theorem~\ref{thm:mainpressure} and Corollary~\ref{corollary1}. No convexity is assumed, so that the elliptic and the hyperbolic models are covered at once. This recovers \cite[Theorem~1.1]{CIM26} and shows that the supremum can be restricted to bounded paths.
\item The pressure converges to its limit with an error of order $N^{-1/4}$, Theorem~\ref{cor:sg-quantitative}. The same scale appears in \cite{BM26}.
\item The method applies to the bipartite model with one Ising and one spherical species, Proposition~\ref{prop:sg-ising-spherical}. This is the model to which the Hopfield model with Gaussian patterns reduces once the radius of the hidden layer is fixed \cite{CCM26letter}. The solution of the mixed model is also derived in \cite{MourratHofield}.
\item The method extends to the multiscale spin-glass models \cite{ContucciMingione2019,CCMT26}, in which the disorder of the interaction is itself hierarchical. Proposition~\ref{prop:sg-ms-pressure} gives their pressure in the multispecies non-convex setting.
\item The concentration estimate is proved in a general form, Theorem~\ref{concentrationhiersarchy}, which allows compact spin spaces, disorder revealed along the hierarchy, and a class of non-Gaussian disorders.
\end{itemize}

The two ingredients of the proof, convexity and concentration, are seen at work most clearly in two simpler settings, which we treat in Appendix~\ref{sec:ni-endpoint}. In Bayes-optimal inference the Nishimori identity makes the pressure jointly convex in the strengths of the Gaussian channels \cite{ContucciMoritaNishimori}; in deterministic mean-field models, where the result is Varadhan's formula, the pressure is convex in the interpolation parameter by construction. In both cases two tangent inequalities and the concentration of the order parameter at a single endpoint give the variational formula, with no assumption of convexity on the interaction. In a spin glass neither convexity is available: the adaptive path and the hierarchical concentration take its place.

The paper is organized as follows. Section~\ref{sec:model} defines the model, Guerra's field and the variational functional. Section~\ref{sec:results} states the main results and Section~\ref{sec:extensions} their extensions. Section~\ref{sec:proofmain} contains the proofs: the sum rule, the concentration lemma, the upper and the lower bound. The proofs of the extensions follow in the same section. Section~\ref{sec:conclusions} contains the conclusions and some perspectives. Appendix~\ref{sec:appendix} collects the construction of Guerra's field and the Ruelle probability cascades, and proves the concentration theorem. Appendix~\ref{sec:ni-endpoint} treats the Bayes-optimal and deterministic examples.

\section{Multispecies spin glass model}\label{sec:model}
Let $\sigma=(\sigma_i)_{i\leq N}\in\{-1,1\}^N$ be a configuration of $N$ spin particles, more precisely \textbf{multispecies particles}: we  assume that they   can be grouped in a finite number of species $\{1,\ldots,S\}$:
\begin{align}\label{eq:multispeciesstrucure}
&
\{1,\ldots,N\}=\bigsqcup_{s=1}^S I_s\,,
\qquad N_s:=|I_s|\,\\
&\lambda_N=(\lambda_{s,N})_{s\leq S}\,,\qquad\lambda_{s,N}:= \frac{N_s}{N}
\end{align}

Set $\Sigma_N:=\{-1,1\}^N$. We denote by $\E_{\sigma}(\cdot)=2^{-N}\sum_{\sigma\in\Sigma_N}(\cdot)$.  We consider random interactions described by Gaussian process with covariance matrix in the following class:
\begin{definition}[Covariance functions]\label{def:covariance}
For each integer $k\geq1$   consider  a collection of parameters $\beta=(\beta_{s_1,\ldots, s_k})\in \R^{S^k}$ and the function $\xi:[-1,1]^S\to \R$ defined as 
\be\label{eq:covaseries}
\xi(x)=\sum_{k\geq1}\sum_{s_1,\ldots,s_k\leq S }\,\beta_{s_1,\ldots,s_k}^{2}x_{s_1}\cdots x_{s_k}\,,\quad x=(x_s)_{s\leq S}\in [-1,1]^S.
\ee
We assume  $\xi$ to have  $C^2$ regularity with 
\begin{align}\label{eq:sg-constants}
 M_\xi:=\sup_{x\in[-1,1]^S}\|\nabla^2\xi(x)\|_{\mathrm{op}}<\infty,
 \qquad
 L_\xi:=\sup_{x\in[0,1]^S}\|\nabla\xi(x)\|_\infty<\infty,
\end{align}
and  the coefficients $\beta$ are such that the series \eqref{eq:covaseries} is absolutely convergent on  the full cube $[-1,1]^S$.
\end{definition}

\begin{remark}\label{rematkorthant} Since $\xi$ has  nonnegative coefficients then $\partial_s\xi\geq0$ and $\partial_{ss'}\xi\geq0$ on $[0,1]^S$. This entrywise sign of the first and second derivatives on the positive orthant is the structural property of $\xi$ we require.  It says nothing on the signature of the Hessian, which may be indefinite.
\end{remark}

The  interacting part of the Hamiltonian of  a multispecies spin glass model is a centered Gaussian process $X_N$ with covariance
\be
 \E \,X_N(\sigma^{1})X_N(\sigma^{2})=N\xi(R_{12})\,,\quad \sigma^{1},\sigma^{2}\in\{-1,1\}^N\label{eq:sg-covariance}
 \ee
where 
\begin{align}\label{eq:species_overlaps_definition}
    R_{12,s}=\frac{1}{N} \sum_{i\in I_s}\sigma^{1}_i\sigma^{2}_i\,,\quad R_{12}=(R_{12,s})_{s\leq S}\in[-1,1]^S\,
\end{align}
are called the $s$-overlap and the vector overlap respectively. 

We aim at computing the large $N$ limit of the quenched pressure per particle
\begin{align}\label{eq:quenched_PPP_Spin_glasses}
P_{N}:=\frac{1}{N}\E\log\E_{\sigma} \exp\big(X_N(\sigma)-\frac{N}{2}\xi(R_{11})\big)
\end{align}
within the assumption that the  relative sizes vector $\lambda_N=(\lambda_{s,N})_{s\leq S}$ is such that  
 \be
\lambda_{s,N}\longrightarrow\lambda_s>0,
\label{eq:sg-proportions}
\ee

\subsection{Multispecies Guerra's field }

Fix an integer $r\geq2$ and consider a Ruelle Probability Cascade (RPC)  associated to equally spaced mass parameters $a=(a_{\ell})_{\ell\leq r}$, namely 
\be\label{equallyspaced}
a_\ell=\frac \ell r,\qquad 1\leq \ell<r.
\ee
The  definition  and properties of RPC are collected in Appendix~\ref{sec:RPC}, here we just mention that a RPC is  associated to a random measure on $\N^{r-1}$. It's convenient to view $\N^{r-1} $ as the leaves of a  tree of depth $r-1$. For $\alpha=(n_1,\ldots,n_{r-1})\in\N^{r-1}$, write $\alpha|_k=(n_1,\ldots,n_k)$ with $\alpha|_0=\varnothing$. The common-prefix depth of two leaves is
\be\label{dwedge1}
\alpha\wedge\beta
:=\max\{0\leq \ell\leq {r-1}:\alpha|_\ell=\beta|_\ell\}.
\ee
Set also
\be
L(\alpha,\beta):=1+\alpha\wedge\beta\in\{1,\ldots,r\}\,,\qquad \alpha,\beta\in\N^{r-1}.
\ee 

\begin{definition}
A  \textbf{covariance array} is an element of the set 
\be\label{eq:sg-arrays}
\mathcal P^r
:=
\left\{
p=(p_\ell^s):
0=p_{0}^s\leq p_1^s\leq\cdots\leq p_r^s<\infty
\text{ for every }s
\right\}.
\ee
In other words an element of $\mathcal P^r$  is a sequence  of $r$ vectors in $ \R_+^S$ componentwise  non decreasing.
\end{definition}

Given $a$ in \eqref{equallyspaced}  and $p\in \mathcal P^r$ one can construct  a  nondecreasing càdlàg path  with at most $r$ jumps  $p=(p^s)_{s\leq S}: [0,1)\to \R_+^S$ by setting for any $s\leq S$:
\be\label{eq:path}
p^s(u)
:=
\sum_{\ell=1}^r
p_\ell^s\,
\mathds{1}_{[(\ell-1)/r,\,\ell/r)}(u),
\qquad u\in[0,1).
\ee
 Notice that  since  the sequence $a$ is fixed, once $r$ is given a covariance array $p$ determines uniquely the  path  \eqref{eq:path}. Because of the above correspondence, we will refer to elements  of $\mathcal P^r$ also as  \textbf{covariance paths}. Fix some $p\in  \mathcal P^r$ and set
\be
A_{\ell}:=\operatorname{diag}
\bigl(p_{\ell+1}^{s(i)}-p_\ell^{s(i)}\bigr)_{i=1}^N\,,\quad 0\leq \ell\leq r-1
\ee
where $s(i)=s$ if $i\in I_s$. Consider a centered Gaussian family $z(p)=(z_{\alpha}(p))_{\alpha\in\N^{r-1}}$, with each $z_\alpha(p)\in\R^N$, independent of $X_N$ and the RPC, with covariance
\begin{align}\label{eq:covonebody}
\E[z_\alpha z_\beta^{\mathsf T}]
=
\operatorname{diag}
\bigl(p_{1+\alpha\wedge\beta}^{s(i)}\bigr)_{i=1}^N
=
\operatorname{diag}
\bigl(p_{L(\alpha,\beta)}^{s(i)}\bigr)_{i=1}^N.
\end{align}
Equivalently, componentwise $\E[z_{i,\alpha}z_{j,\beta}] = \delta_{ij}\,p_{L(\alpha,\beta)}^{s(i)}$. Notice that $d(\alpha,\beta):=r-L(\alpha,\beta)$  is a distance on the leaves of the tree satisfying the ultrametric inequality. 

\begin{remark}
An explicit construction of the  Gaussian process $z(p)$ is given in Appendix~\ref{M}. 
\end{remark}

\begin{definition}[One-body functional]\label{def1body}
Fix an integer $r\geq2$  denote by  $(\nu_{\alpha})_{\alpha\in\N^{r-1}}$ the weights  of the RPC on $\N^{r-1}$ with  equally spaced mass parameters.  Given a covariance  path $p\in\mathcal P^r$ we define
\begin{align}
\varphi_{N,r}(p)
&:=
\frac1N\E\log\left[\,
\sum_{\alpha\in\N^{r-1}}\nu_\alpha\,
\E_{\sigma}
\exp\left(
\sum_{s=1}^S\sum_{i\in I_s}
z_{i,\alpha}(p)\sigma_i
\right)
\right]
-\frac12\sum_{s=1}^S\lambda_{s,N}\,p_r^s
\label{eq:sg-onebody}
 \end{align}
and refer to it as one body functional associate to the path $p$.
\end{definition}

\begin{definition}[RPC recursion]
Consider a one dimensional  step path $q:[0,1]\to\R_+$ of the form \eqref{eq:path} associated to a non decreasing sequence $(q_\ell)_{0\leq \ell\leq r}$ as in \eqref{eq:sg-arrays}. Let $\eta_0,\ldots,\eta_{r-1}$ be independent standard Gaussian random variables and set
\be
X_{r-1}
=
\log\cosh\left(
\sum_{\ell=0}^{r-1}
\sqrt{q_{\ell+1}-q_\ell}\,\eta_\ell
\right).
\ee
For $\ell=r-1,\ldots,1$, define
\be
X_{\ell-1}(\eta_0,\ldots,\eta_{\ell-1})
=
\frac1{a_{\ell}}
\log\E_{\eta_\ell}
\exp\bigl(a_{\ell}X_\ell\bigr).
\ee
and finally set 
\be
\psi(q)=X_{-1}:=\E_{\eta_0}X_0.
\ee
\end{definition}

The one body functional \eqref{eq:sg-onebody} has the following representation:

\begin{lemma}
Given an $S$-dimensional probability vector $\rho$ and $p\in\mathcal{P}^r$ set 
\begin{align}\label{eq:Gammarho}
\Gamma_\rho(p)
:=\sum_{s=1}^S\rho_s\gamma(p^s)\,,\quad 
\gamma(p^s):=\psi(p^s)-p_r^s/2
 \end{align}
 Then $\varphi_{N,r}(p)= \Gamma_{\lambda_N}(p)$ where $\lambda_N=(\lambda_{s,N})_{s\in S}$. 
\end{lemma}

\begin{proof}
Observe that $\E_{\sigma} \exp\left( \sum_{s=1}^S\sum_{i\in I_s} z_{i,\alpha}(p)\sigma_i \right)$ factorizes over spins of the same species. Hence, the claim is  a direct consequence of proposition \ref{RPCintegration}. 
\end{proof}

We will use the following result:

\begin{proposition}\label{pro:l1extension}
The  functional $p\mapsto \Gamma _{\rho}(p)$ extends continuously in the $L^1$ norm to nonnegative nondecreasing integrable paths:
\be
\mathcal P
:=
\left\{
p=(p^s)_{s\leq S}\in L^1([0,1];\R_+^S): 
p^s\text{ is nondecreasing  for every }s
\right\},
\label{eq:sg-path-spaces}
\ee
The finite-step definitions agree whenever two arrays represent the same path, and the extension is unique. Moreover 
\begin{align}
 \Gamma_\rho((1-\theta)p+\theta q)
 &\geq(1-\theta)\Gamma_\rho(p)+\theta\Gamma_\rho(q),
 &0\leq\theta\leq1,\label{eq:sg-concavity}\\
 |\Gamma_\rho(p)-\Gamma_\rho(q)|
 &\leq\frac12\sum_s\rho_s\|p^s-q^s\|_{L^1}.
 \label{eq:sg-Lipschitz}
\end{align}
\end{proposition}
\begin{proof}
With the convention $\gamma(p)=-\psi_\circ(p/2)$, the extension and concavity follow from \cite[Propositions~2.1--2.2 and Corollary~2.3]{CIM26}. The $L^1$ Lipschitz estimate also follows from \cite[Theorem~1]{Gue03} by using quantile paths and comparing at a common terminal variance. For fixed mass parameters, the finite-array concavity follows from \cite[Proposition~2.4]{CIM26}, with coincident heights covered by continuity. Concavity on the full path space is also proved in \cite[Theorem~1.8]{Ho26}.
\end{proof}

\begin{definition}
For a given $r\geq 2$ and probability vector $\rho$ in $S$-dimension set 
\be
\mathcal M^r_{\rho}
:=
\left\{
m\in\mathcal P^r:
0\leq m_\ell^s\leq\rho_s\text{ for every }\ell,s\right\}
\ee
 For a given $(m,p)\in \mathcal{M}^r_{\rho}\times \mathcal{P}^r$ define the variational functional
\begin{align}
 \Phi^r_\rho(m,p)
 =\Gamma_\rho(p)+\frac12\int_0^1p(u)\cdot m(u)\,du
                   -\frac12\int_0^1\xi(m(u))\,du.
 \label{eq:sg-functional}
\end{align}
\end{definition}

\section{Main results}\label{sec:results}

\begin{theorem}[Finite $r$ approximation]\label{thm:mainpressure}
For a given $r\geq 2$ define
\be
\Phi^r_{\lambda}:=\inf_{m\in\mathcal{M}^r_{\lambda}}\sup_{p\in\mathcal{P}^r} \Phi^r_{\lambda}(m,p)
\ee
then there exists a $C>0$ independent of $N$ and $r$ such that 
\be\label{eq:ULbounds}
\Phi^r_{\lambda}-Cr^{-1/3}\leq 
\liminf_{N\to\infty}P_N\leq\limsup_{N\to\infty}P_N\leq \Phi^r_{\lambda} +Cr^{-1/3}
\ee
\end{theorem}

Assuming the validity of Theorem \ref{thm:mainpressure}, one can send $r\to\infty$ in  \eqref{eq:ULbounds} to get an expression  for $\lim_{N\to\infty}P_N$. Indeed one  can use the extension of $\Gamma_\rho $ in Proposition \ref{pro:l1extension} to define $\Phi_\rho$ by the same formula as \eqref{eq:sg-functional} on $\mathcal M_\rho\times\mathcal P$, where
\[
\mathcal M_\rho:=\{m\in\mathcal P:0\leq m^s\leq\rho_s
\text{ almost everywhere for every }s\}.
\]
Hence the following holds:

\begin{corollary}\label{corollary1}
\be\label{eq:corollary1}
\lim_{N\to\infty}P_N=\lim_{r\to\infty}\Phi^r_{\lambda} = \inf_{m\in\mathcal{M}_{\lambda}}\sup_{p\in\mathcal{P}} \Phi_{\lambda}(m,p)
\ee
Moreover, set $M_0:=\max\{1,L_\xi\}$ and $\mathcal P_{M_0}:=\{p\in\mathcal P:p^s\leq M_0\}$, then
\be
\lim_{N\to\infty}P_N
=\inf_{m\in\mathcal M_\lambda}
\sup_{p\in\mathcal P_{M_0}}\Phi_\lambda(m,p).
\ee
in other words the supremum in \eqref{eq:corollary1} can be restricted to a compact space.
\end{corollary}

The next result is about the finite size correction to the formula \eqref{eq:corollary1}.

\begin{theorem}[Finite $N$ approximation]\label{cor:sg-quantitative}
Let
\begin{align*}
 M_0:=\max\{1,L_\xi\}\,\quad C_\xi:=\frac{C_0M_\xi}{4}\,,\quad d_N:=|\lambda_N-\lambda|_1. 
\end{align*}
For every $N\geq1$, one has
\begin{align}\label{eq:sg-quantitative-rate}
-(2+C_\xi)N^{-1/4}
-\left(M_0+\frac{L_\xi}{2}\right)d_N
&\leq P_N-\inf_{m\in\mathcal M_\lambda}\sup_{p\in\mathcal P}
\Phi_\lambda(m,p)
\nonumber\\
&\leq(2+C_\xi)N^{-1/4}+\frac{L_\xi}{2}d_N.
\end{align}
\end{theorem}

\section{Extensions}\label{sec:extensions}

The variational formula in Theorem \ref{thm:mainpressure} we proved for the model \eqref{eq:quenched_PPP_Spin_glasses} can be extended in various directions.

\subsection{External field}
One can consider a deterministic external field which is constant within each species:
\be\label{eq:extdetfield}
H_h(\sigma):=\sum_{s=1}^S h_s\sum_{i\in I_s}\sigma_i,
\qquad h\in\R^S.
\ee
This field breaks the coordinate-wise spin-flip symmetry used to remove the spin conditioning in the concentration argument. Nevertheless the same strategy in \cite{BM26} works: one first fixes the magnetization of each species and then restore the field by optimizing over these magnetizations. 

\begin{definition}[Magnetization slices]
For an integer vector $\mathbf k=(k_s)_{s=1}^S$, with $0\leq k_s\leq N_s:=|I_s|$, set
\[
\Omega_{N,\mathbf k}
:=
\left\{
\sigma\in\{-1,1\}^N:
|\{i\in I_s:\sigma_i=1\}|=k_s
\text{ for every }s
\right\},
\qquad
m_{N,\mathbf k,s}:=\frac{2k_s}{N_s}-1.
\]
We write $m_{N,\mathbf k}:=(m_{N,\mathbf k,s})_{s=1}^S$.
\end{definition}

The external field is constant on each slice, we therefore remove it temporarily and define
\[
P_{N,\mathbf k}
:=
\frac1N\E\log Z_{N,\mathbf k},
\qquad
Z_{N,\mathbf k}
:=
2^{-N}\sum_{\sigma\in\Omega_{N,\mathbf k}}
\exp\left(
X_N(\sigma)-\frac N2\xi(\lambda_N)
\right).
\]

\begin{definition}[One body functional]
For a scalar finite-step covariance path $p$, let $\psi_b(p)$ denote the RPC recursion with terminal function $x\mapsto\log\cosh(b+x)$, and set
\[
\gamma_b(p):=\psi_b(p)-\frac12p_r.
\]
Define
\be\label{eq:sg-slice-onebody}
\gamma_x^{\mathrm{sl}}(p)
:=
\inf_{b\in\R}\{\gamma_b(p)-bx\},
\qquad x\in[-1,1].
\ee
For a probability vector $\rho$ and a prescribed magnetization $m=(m_s)_{s=1}^S\in[-1,1]^S$, set
\[
\Gamma_{\rho,m}^{\mathrm{sl}}(p)
:=
\sum_{s=1}^S
\rho_s\gamma_{m_s}^{\mathrm{sl}}(p^s).
\]

For $r\geq2$, define
\be\label{eq:sg-slice-value-r}
\Phi_r^{\mathrm{slice}}(m)
:=
\inf_{q\in\mathcal M_\lambda^r}
\sup_{p\in\mathcal P^r}
\left\{
\Gamma_{\lambda,m}^{\mathrm{sl}}(p)
+\frac12\int_0^1p(u)\cdot q(u)\,du
-\frac12\int_0^1\xi(q(u))\,du
\right\}.
\ee
\end{definition}
The proof of the following slice estimates is given in Section~\ref{sec:proof-slices}.
\begin{proposition}[Finite-hierarchy bounds on slices]\label{peop:slices}
Assume $\lambda_N\to\lambda$ with $\lambda_s>0$. Let $(\mathbf k_N)_N$ be a sequence of admissible magnetization indices such that
\[
m_{N,\mathbf k_N}\longrightarrow m\in[-1,1]^S.
\]
Then, for every fixed $r\geq2$,
\begin{align}\label{eq:sg-slice-finite-r}
\Phi_r^{\mathrm{slice}}(m)-Cr^{-1/3}
&\leq
\liminf_{N\to\infty}P_{N,\mathbf k_N}
\nonumber\\
&\leq
\limsup_{N\to\infty}P_{N,\mathbf k_N}
\leq
\Phi_r^{\mathrm{slice}}(m)+Cr^{-1/3},
\end{align}
where $C$ depends on $\xi$ but is independent of $r$ and $m$. Hence taking $r\to\infty$ 
\be
\lim_{N\to\infty}P_{N,\mathbf k_N}= \Phi^{\mathrm{slice}}(m):=\lim_{r\to\infty}\Phi_r^{\mathrm{slice}}(m).
\ee

Moreover, $\Phi^{\mathrm{slice}}$ is continuous on $[-1,1]^S$, and
\[
\lim_{N\to\infty}
\sup_{\mathbf k}
\left|P_{N,\mathbf k}
-\Phi^{\mathrm{slice}}(m_{N,\mathbf k})\right|
=0,
\]
where the supremum is over all admissible magnetization indices.
\end{proposition}

Finally one can restore the external field, let $P_N(h)=N^{-1}\E\log Z_N(h)$, with
\[
Z_N(h):=2^{-N}\sum_{\sigma\in\{-1,1\}^N}
\exp\left(X_N(\sigma)+H_h(\sigma)-\frac N2\xi(\lambda_N)\right).
\]
The exact decomposition
\[
Z_N(h)=\sum_{\mathbf k}
\exp\left(N\sum_s\lambda_{s,N}h_s m_{N,\mathbf k,s}\right)
Z_{N,\mathbf k}
\]
contains at most $(N+1)^S$ terms. The log-sum-exp error, after division by $N$, is at most $S\log(N+1)/N$. Moreover, the Gaussian Lipschitz bound, uniformly over the slices, gives
\[
\frac1N\E\max_{\mathbf k}
\left|\log Z_{N,\mathbf k}-\E\log Z_{N,\mathbf k}\right|
\leq C_\xi\sqrt{\frac{S\log(N+1)}N}.
\]
Thus the random maximum can be replaced by the maximum of the expected slice pressures, with a vanishing error. The uniform convergence above, continuity of $\Phi^{\mathrm{slice}}$, and density of the admissible magnetizations yield the same formula as \cite[Theorem~10.1]{BM26}:
\be\label{eq:sg-external-field-formula}
\lim_{N\to\infty}P_N(h)
=\sup_{m\in[-1,1]^S}
\left\{\sum_s\lambda_s h_s m_s+\Phi^{\mathrm{slice}}(m)\right\}.
\ee

\subsection{The bipartite Ising--spherical model.}
It's also clear that one can consider spins other than Ising type. A particularly interesting setting  is the simultaneous presence of  Ising and spherical spins. Indeed Hopfield-like interactions   can be mapped into a non convex multispecies spin glasses with mixed Ising-spherical spins \cite{MourratHofield}. For concreteness consider the case $S=2$ when one species consists of Ising spins and the other is spherical. Let $N_1+N_2=N$, assume that $\lambda_{s,N}:=N_s/N\to\lambda_s>0$, and set
\be
\Omega_N
:=
\{-1,1\}^{N_1}\times\mathbb S_{N_2},
\qquad
\mathbb S_n:=\{x\in\R^n:|x|^2=n\}.
\ee
Equip $\Omega_N$ with the product probability measure
\be
\rho_N(d\sigma)
:=
\left(
2^{-N_1}\sum_{\varepsilon\in\{-1,1\}^{N_1}}
\delta_\varepsilon(d\sigma^{(1)})
\right)
\mu_{N_2}(d\sigma^{(2)}),
\ee
where $\mu_n$ is normalized surface measure on $\mathbb S_n$. For independent standard Gaussian variables $(g_{ij})_{i\leq N_1,j\leq N_2}$, define
\be
X_N(\sigma;g)
:=
\frac{\beta}{\sqrt N}
\sum_{i=1}^{N_1}\sum_{j=1}^{N_2}
g_{ij}\sigma_i^{(1)}\sigma_j^{(2)},
\qquad \beta\geq0.
\ee
The covariance of the process is then 
\be
\E X_N(\sigma^1)X_N(\sigma^2)
=
N\xi(R_{12}),
\qquad
\xi(x_1,x_2):=\beta^2x_1x_2.
\ee

The quenched  pressure of the model is
\[
P_N
:=
\frac1N\E\log
\int_{\Omega_N}
\exp\left(
X_N(\sigma)
-\frac{N\beta^2}{2}\lambda_{1,N}\lambda_{2,N}
\right)\rho_N(d\sigma).
\]

Let $\gamma_{\mathrm I}:=\gamma$ be the Ising one-body functional defined in \eqref{eq:Gammarho}. For a one dimensional step path $p$ as in \eqref{eq:sg-arrays}, define the spherical one-body functional by
\be
\gamma_{\mathrm S}(p)
:=
\lim_{n\to\infty}
\left\{
\frac1n\E\log
\sum_{\alpha\in\N^{r-1}}\nu_\alpha
\int_{\mathbb S_n}
e^{z_\alpha(p)\cdot x}\,\mu_n(dx)
-\frac12p_r
\right\},
\ee
where $\E[z_{i,\alpha}(p)z_{j,\beta}(p)] =\delta_{ij}p_{L(\alpha,\beta)}$. It's a standard fact \cite[Lemma~2.9 and Proposition~2.11] {ChenMourratSpherical26} that $\gamma_{\mathrm S }$ exists, is concave in $p$, and
\be
|\gamma_{\mathrm S}(p)-\gamma_{\mathrm S}(q)|
\leq\frac12\|p-q\|_{L^1}.
\ee
It therefore extends uniquely to nonnegative, nondecreasing integrable paths. Set
\[
\Gamma_\lambda^{\mathrm{IS}}(p)
:=
\lambda_1\gamma_{\mathrm I}(p^1)
+\lambda_2\gamma_{\mathrm S}(p^2).
\]
The same formula defines $\Gamma_\rho^{\mathrm{IS}}$ for any probability vector $\rho$.
\begin{proposition}[The bipartite Ising--spherical pressure]
\label{prop:sg-ising-spherical}
For the model defined above, with $\lambda_{s,N}\to\lambda_s>0$,
\begin{align}\label{eq:ising-spherical-formula}
\lim_{N\to\infty}P_N
=
\inf_{m\in\mathcal M_\lambda}
\sup_{p\in\mathcal P}
\left\{
\Gamma_\lambda^{\mathrm{IS}}(p)
+\frac12\int_0^1p(u)\cdot m(u)\,du
-\frac{\beta^2}{2}\int_0^1m^1(u)m^2(u)\,du
\right\}.
\end{align}
\end{proposition}

The proof is given in Section~\ref{sec:proof-ising-spherical}.

\subsection{Multiscale interaction}The same method applies when the interaction disorder itself has a hierarchical structure. This class of model has been introduced in \cite{ContucciMingione2019} in the  case of one species. Here we consider the multispecies version. Fix an integer $r_0\geq1$, mass parameters
\[
0=\zeta_{-1}<\zeta_0<\cdots<\zeta_{r_0-1}<\zeta_{r_0}=1,
\]
and symmetric matrices $\Delta(1),\ldots,\Delta(r_0)$ with nonnegative entries. No positive semidefiniteness is assumed. Set
\[
B(u):=\sum_{j=1}^{r_0}\Delta(j)
\mathds{1}_{[\zeta_{j-1},1)}(u),
\qquad B_*:=\sum_{j=1}^{r_0}\Delta(j).
\]
Let $(\nu_\alpha)_{\alpha\in\N^{r_0}}$ be the RPC associated with $\zeta_0,\ldots,\zeta_{r_0-1}$, and let the centered Gaussian interaction satisfy
\[
\E X_N(\sigma,\alpha)X_N(\tau,\beta)
=N R(\sigma,\tau)^{\mathsf T}
\left(\sum_{j=1}^{\alpha\wedge\beta}\Delta(j)\right)
R(\sigma,\tau),
\]
where $R$ has the normalization \eqref{eq:species_overlaps_definition}. This process is constructed by assigning independent Gaussian coupling increments of variance $\Delta_{st}(j)$ to the nodes at depth $j$ and summing along each branch. Thus entrywise nonnegativity suffices for its existence, even when the species matrices are indefinite. Define the corrected pressure
\be\label{eq:sg-ms-pressure}
P_N^{\mathrm{ms}}
:=
\frac1N\E\log
\sum_\alpha\nu_\alpha\E_\sigma
\exp\left(
X_N(\sigma,\alpha)-\frac N2\lambda_N^{\mathsf T}B_*\lambda_N
\right).
\ee
For $m\in\mathcal M_\rho$ and $p\in\mathcal P$, set
\begin{align}\label{eq:sg-ms-functional}
\Phi_\rho^{\mathrm{ms}}(m,p)
&:=\Gamma_\rho(p)
+\frac12\int_0^1p(u)\cdot m(u)\,du
-\frac12\int_0^1m(u)^{\mathsf T}B(u)m(u)\,du,
\nonumber\\
A_\lambda^{\mathrm{ms}}
&:=\inf_{m\in\mathcal M_\lambda}
\sup_{p\in\mathcal P}\Phi_\lambda^{\mathrm{ms}}(m,p).
\end{align}
Write
\[
M_B:=\sup_u\|B(u)\|_{\mathrm{op}},
\qquad
L_B:=2\sup_u\|B(u)\mathbf1\|_\infty.
\]
For $\xi(u,x):=x^{\mathsf T}B(u)x$, the derivatives $\partial_s\xi$ and $\partial_{ss'}\xi$ are nonnegative on $[0,1]^S$, while its Hessian need not be positive semidefinite. Moreover, $\xi(u,\cdot)$ is $L_B$-Lipschitz there for the $\ell^1$ norm, uniformly in $u$.

\begin{proposition}\label{prop:sg-ms-pressure}
If $\lambda_N\to\lambda$ with $\lambda_s>0$, then
\be\label{eq:sg-ms-limit}
\lim_{N\to\infty}P_N^{\mathrm{ms}}=A_\lambda^{\mathrm{ms}}.
\ee
For the pressure defined with an unnormalized spin sum and without the diagonal correction, add $\log2+\lambda^{\mathsf T}B_*\lambda/2$ to the right-hand side.
\end{proposition}

The proof is given in Section~\ref{sec:proof-multiscale}.

\section{Proofs}\label{sec:proofmain}
\subsection{The interpolation and the sum rule}

We introduce an interpolation parameter $t\in[0,1]$ connecting the interacting system $X_N$ to the one-body system of Definition~\ref{def1body}. The covariance arrays along this interpolation will be chosen to obtain the upper and lower bounds in \eqref{eq:ULbounds}.

Fix an integer $r\geq2$ and a regularization parameter $\kappa>0$. For any fixed $t$ we shall need  a  covariance vector path
\[
 \ \mathcal{P}^r\,\ni\, p(t)\,=\,(p_\ell^s(t))_{1\leq\ell\leq r}^{s\leq S}.\]

We construct $p(t)$ starting with a suitable class of  velocity field. For any $M>0$ set
\be\label{eq:sg-arraysM}
\mathcal P_M^r
:=
\left\{
p=(p_\ell^s):
0=p_{0}^s\leq p_1^s\leq\cdots\leq p_r^s\leq M
\text{ for every }s
\right\}.
\ee

\begin{definition}\label{admissible}
A  map $[0,1]\ni t\mapsto v(t)=(v_\ell^s(t))_{\ell,s}\in\R^{Sr}$ is said to be an \textbf{admissible covariance velocity} if is  continuous and $v(t)\in \mathcal P_M^r$ for all $t$. The covariance  path $p(t)\in \mathcal{P}^r$ associated to an admissible velocity is defined by 
\be\label{discretesampledpath}
p_\ell^s(t)
:=
\kappa\left(1+\frac{\ell}{r}\right)
+\int_0^t v_\ell^s(a)\,da,
\qquad 1\leq\ell\leq r,
\ee
and separately set $p_0^s(t):=0$.
\end{definition}

Hence  by definition $\dot p(t)=v(t)$, moreover since $v(t)\in\mathcal{P}^r_M$ implies
\be\label{eq:admissiblepath}
p_1^s(t)\geq\kappa,
\qquad
p_{\ell+1}^s(t)-p_\ell^s(t)
=
\frac{\kappa}{r}
+\int_0^t
\bigl(v_{\ell+1}^s(a)-v_\ell^s(a)\bigr)\,da
\geq\frac{\kappa}{r}.
\ee
Moreover,
\be
p_r^s(t)\leq2\kappa+M,\qquad p(t)\in\mathcal P_{2\kappa+M}^r.
\ee
Thus the regularization $\kappa$ forces all the covariance matrices  of the path to satisfy the bound  \eqref{covbound} in the hypothesis of Theorem~\ref{concentrationhiersarchy}. 

Summarizing  an admissible velocity determines, for any fixed $t$  a covariance path.  The latter will  be used  to construct the RPC  Gaussian field in the one body functional defined in Definition~\ref{def1body}.  

\begin{definition}[Interpolation]
For any $t\in[0,1]$ the interpolating Hamiltonian and pressure are
\begin{align}
 \mathcal H_t(\sigma,\alpha):
 &=\sqrt{1-t}\,X_N(\sigma)
   +\sum_{s,i\in I_s}z_{i,\alpha}(p(t))\sigma_i-\frac N2\left[(1-t)\xi(\lambda_N)
   +\sum_s\lambda_{s,N}p_r^s(t)\right],
 \label{eq:sg-interpolation}\\
 F_{r,N}(t)
 &:= \frac1N\E\left[\log
       \sum_{\alpha\in\mathbb{N}^{r-1}}\nu_\alpha\,Z_{\alpha,t}\right]\,,\,\quad Z_{\alpha,t}:= \E_{\sigma}
                         e^{\mathcal H_t(\sigma,\alpha)}.
\end{align}
\end{definition}
We now define averages values w.r.t. the measure induced by  $F_{r,N}(t)$ and state their main properties. We refer to Appendix~\ref{sec:guerrafield} for a more detailed discussion on this construction.

\begin{definition}[Replica averages]
Conditionally on the quenched disorder and the RPC weights set 
\be\nu_t(\sigma,\alpha):=\mu_t(\sigma|\alpha)\tilde{\nu}_{\alpha,t}\,\qquad 
\mu_t(\sigma|\alpha):=\dfrac{2^{-N}e^{\mathcal H
_t(\sigma,\alpha)}}{Z_{\alpha,t}}\,,\qquad \tilde{\nu}_{\alpha,t}=\dfrac{\nu_{\alpha} Z_{\alpha,t}}{\sum_{\alpha}\nu_{\alpha} Z_{\alpha,t}}.
\ee
Hence $\nu_t$ is a measure on $\{-1,1\}^N\times\N^{r-1}$. Let $\sigma^1,\alpha^1$ and $\sigma^2,\alpha^2$ two independent samples from $\nu_t$ called \textbf{replicas}. The  replica average  of a function $f$ of two replicas will be denoted by 
\be
\langle f \rangle_t:=\sum_{\sigma^1,\alpha^1}\sum _{\alpha^2,\sigma^2} \nu_t(\sigma^1,\alpha^1)\nu_t(\sigma^2,\alpha^2) f 
\ee

For any $\ell=1,\ldots,r$ 
\begin{align}
 \E\langle f\rangle_{t,\ell}:=
\frac{\E\langle f\mathds{1}_{\{L_{12}=\ell\}}\rangle_t}
{\E\langle\mathds{1}_{\{L_{12}=\ell\}}\rangle_t}
\end{align}
will be called $\ell$-level replica average.
\end{definition}
In particular one can prove two facts that will be used in the following 
\begin{proposition}
For any  choice of the path $p(t)$ as well  all the other parameters of the model, one has
\be\label{eq:mass1r}
\E\langle\mathds{1}_{\{L_{12}=\ell\}}\rangle_t=\frac1r
\ee
and  the conditional mean of  overlap  $R_{12,s}$ of each species $s$: 
\be
 m^s_\ell(t)=\E\langle R_{12,s}\rangle_{t,\ell}.
 \label{eq:sg-conditional-means}\ee
satisfies 
 \be
 0\leq m_1^s(t)\leq\cdots\leq m_r^s(t)\leq\lambda_{s,N}.
 \label{eq:sg-order}
\ee
\end{proposition}
\begin{proof}
The two-replica marked identity (Theorems 6--7 in \cite{PT07}) gives the level masses and identifies each conditional overlap mean with its branch average at depth $\ell-1$. Its nonnegativity and ordering follow from $N^{-1}\E|P_sM_{\ell-1}|^2$ and martingale orthogonality; see Proposition~\ref{prop:gradientrecursion}. 
\end{proof}
Let $p,m$  arrays  of dimension $r$,  we introduce  the pairing and the covariance average
\begin{align}
 \langle p,m\rangle^{(r)}:=\frac1r\sum_{\ell=1}^rp_\ell\cdot m_\ell,
 \qquad H_r(m):=\frac1r\sum_{\ell=1}^r\xi(m_\ell).
\end{align}
Set also $m_{\ell}(t)= ( m^s_{\ell}(t))_{s=1}^S$ for $1\leq \ell\leq r$. Hence the following holds

\begin{lemma}[Sum rule]\label{lem:sumrule}
For every admissible covariance trajectory $p(t)$ with initial condition \eqref{discretesampledpath}, one has
\begin{align}
 P_N
 &=\varphi_{N,r}(p(1))
   +\frac12\int_0^1\left[
      \langle v_t,m(t)\rangle^{(r)}-H_r(m(t))-D_{N,r}(t)\right]dt
   +e_{N,r},
 \label{eq:sg-sum-rule}
\end{align}
where $|e_{N,r}|\leq\kappa$ and 
\begin{align}
 D_{N,r}(t)
 &=\frac1r\sum_{\ell=1}^r
   \Big(\E\langle\xi(R_{12})\rangle_{t,\ell}-\xi(m_\ell(t))\Big).
 \label{eq:sg-defect}
\end{align}
\end{lemma}
\begin{proof}
The computation below is standard; see \cite{Pan13} for its justification on the full cascade.

The $t$-derivative of $F_{r,N}(t)$ is $\dot F_{r,N}(t)=\frac1N\E\left\langle \frac{d}{dt}\mathcal H_t \right\rangle_t$. Now  
\begin{align}\label{eq:sg-dH}
 \frac{d}{dt}\mathcal H_t=-\frac{X_N(\sigma)}{2\sqrt{1-t}}
 +\sum_{s,i\in I_s}\frac{d}{dt} \left(z_{i,\alpha}(p(t))\right)\,\sigma_i
 +\frac N2\xi(\lambda_N)-\frac N2\sum_s\lambda_{s,N}\dot p^s_r(t).
\end{align}
Gaussian integration by parts  on $X_N(\sigma)$ gives
\begin{align*}
 \E\langle X_N(\sigma)\rangle_t
 =\sqrt{1-t}\,N\big(\xi(\lambda_N)-\E\langle\xi(R_{12})\rangle_t\big)\,,
\end{align*}
where we used that $R_{11,s}=\lambda_{s,N}$. Hence the first term of \eqref{eq:sg-dH} contributes $-\frac12\xi(\lambda_N)+\frac12\E\langle\xi(R_{12})\rangle_t$ to $\dot F_{r,N}$, and the term $\frac N2\xi(\lambda_N)$ cancels its first part.  For the RPC field term, use a common Gaussian realization of the fields along the trajectory and write $z_{i,\alpha}(t):=z_{i,\alpha}(p(t))$. Since the increments are strictly positive, differentiation gives the cross-covariance identity
\be
\E[\dot z_{i,\alpha}(t)z_{j,\beta}(t)]
=\frac12\delta_{ij}\,\dot p_{L(\alpha,\beta)}^{s(i)}(t),
\qquad 0<t<1.
\ee

Using Gaussian integration by parts on the time derivative of the RPC field and collecting all the terms one gets
\begin{align}
 \dot F_{r,N}(t)&=
 \frac12\E\langle\xi(R_{12})\rangle_t
 -\frac12\sum_{s,\ell}\dot p_\ell^s(t)
       \E\langle R_{12,s}\mathds{1}_{\{L_{12}=
       \ell\}}\rangle_t\\
 &=\frac12\E\langle\xi(R_{12})\rangle_t
  -\frac12\langle v_t,m(t)\rangle^{(r)}.
 \label{eq:sg-derivative}
\end{align}
where in the  first  equality we used Gaussian integration by parts on the process  $\mathcal H_t(\sigma,\alpha)$ while in the the last equality we used  \eqref{eq:mass1r}. The endpoints satisfy
\begin{align}
 F_{r,N}(1)&=\varphi_{N,r}(p(1)),
 &|F_{r,N}(0)-P_N|&\leq\kappa.
\end{align}
The second bound follows by switching off the initial covariance and integrating its first derivative. Integrating \eqref{eq:sg-derivative} now gives the  sum rule  \eqref{eq:sg-sum-rule}
\end{proof}

\subsection{Hierarchical concentration}

The next lemma gives an  upper control on the quantity $D_{N,r}(t)$ in \eqref{eq:sg-defect} which is uniform in the choice of the path and the parameter $t$.
\begin{lemma}[Concentration]\label{hierachicalconc}
Fix $\kappa>0$. For $t\in[0,1]$ and $p\in\mathcal P^r$ satisfying
\[
p_1^s\geq\frac\kappa r,\qquad
p_{\ell+1}^s-p_\ell^s\geq\frac\kappa r,
\qquad 1\leq\ell<r,\quad 1\leq s\leq S,
\]
let $D_{N,r}(t;p)$ denote the defect with covariance held equal to $p$. There exists a universal constant $C_0$ such that
\be\label{eq:sg-remainder-bound}
|D_{N,r}(t;p)|
\leq\frac{C_0M_\xi}{2}
\left((\kappa N)^{-1/3}+r^{-1/3}\right).
\ee
The estimate is uniform over all such $(t,p)$ and therefore applies along every admissible covariance trajectory.
\end{lemma}
\begin{proof}
Fix $t\in[0,1]$ and a covariance array $p$ satisfying the stated bounds. We suppress $p$ in the notation for the defect and conditional means. We aim to  apply Theorem~\ref{concentrationhiersarchy} to the multiscale measure associated with the interpolating Hamiltonian \eqref{eq:sg-interpolation}. Terms independent of both $\sigma$ and $\alpha$ do not affect this measure, so its interacting Hamiltonian can be taken to be
\[
H(\sigma;g)=\sqrt{1-t}\,X_N(\sigma;g).
\]
Realize the finite Gaussian family $(X_N(\sigma))_\sigma$ as a linear function of a standard Gaussian vector $g$. Then
\[
V_{\mathrm{int}}(g)=\frac12|g|^2,
\qquad
\nabla_g^2H(\sigma;g)=0,
\]
and the curvature condition \eqref{eq:curvaturecondition} of Theorem~\ref{concentrationhiersarchy} holds with $\chi=0$. The covariance matrices of the RPC Gaussian fields are 
\[
A_0(t)
=
\operatorname{diag}
\bigl(p_1^{s(i)}\bigr)_{i=1}^N,
\qquad
A_\ell(t)
=
\operatorname{diag}
\bigl(p_{\ell+1}^{s(i)}-p_\ell^{s(i)}\bigr)_{i=1}^N,
\quad 1\leq\ell\leq r-1.
\]
The assumed lower bounds imply
\[
A_\ell(t)\succeq\frac{\kappa}{r}I_N,
\qquad 0\leq\ell\leq r-1.
\]

It remains to verify  conditional-mean invariance \eqref{eq:transitivegroup}. For every $\varepsilon\in\{-1,1\}^N$, the transformation $\sigma_i\mapsto\varepsilon_i\sigma_i$ preserves every species overlap when applied simultaneously to two configurations. Hence \eqref{eq:sg-covariance} implies that the Gaussian interaction has the same law after this transformation. Also the RPC fields  are invariant under the corresponding sign changes of the field coordinates. The resulting simultaneous transformation preserves the joint multiscale law and each $L_{\ell,s}$. Since these transformations act transitively on $\{-1,1\}^N$, the conditional mean $\E[L_{\ell,s}\mid\sigma=\tau]$ does not depend on $\tau$. The two-replica marked identity in Proposition~\ref{prop:RPC-two-marks} identifies conditioning on $L_{12}=\ell$ with the replica average at branch depth $\ell-1$, for $1\leq\ell\leq r$. Therefore Theorem~\ref{concentrationhiersarchy} gives
\begin{align*}
\mathcal W_{N,r}(t)
&:=
\frac1r\sum_{\ell=1}^r\sum_{s=1}^S
\E\left\langle
\bigl(R_{12,s}-m_\ell^s(t)\bigr)^2
\right\rangle_{t,\ell}\\
&\leq
C_0\left((\kappa N)^{-1/3}+r^{-1/3}\right),
\end{align*}
where $C_0$ is universal. In particular, this bound is uniform in $t$ and in the covariance profile, provided the same lower increment bound holds.

We now estimate the remainder \eqref{eq:sg-defect}. By \eqref{eq:sg-constants}, Taylor's formula gives
\[
\left|
\xi(x)-\xi(m)-\nabla\xi(m)\cdot(x-m)
\right|
\leq\frac{M_\xi}{2}|x-m|^2,
\qquad x,m\in[-1,1]^S.
\]
For each separation level $\ell$, the definition \eqref{eq:sg-conditional-means} implies
\[
\E\langle R_{12}-m_\ell(t)\rangle_{t,\ell}=0.
\]
Consequently, the linear term in Taylor's formula vanishes after averaging, and
\begin{align*}
&\left|
\E\langle\xi(R_{12})\rangle_{t,\ell}
-\xi(m_\ell(t))
\right|\\
&\qquad\leq
\frac{M_\xi}{2}
\E\left\langle
|R_{12}-m_\ell(t)|^2
\right\rangle_{t,\ell}.
\end{align*}
Summing over $\ell$ and using \eqref{eq:sg-defect}, we obtain
\begin{align*}
|D_{N,r}(t)|
&\leq
\frac{M_\xi}{2r}
\sum_{\ell=1}^r\sum_{s=1}^S
\E\left\langle
\bigl(R_{12,s}-m_\ell^s(t)\bigr)^2
\right\rangle_{t,\ell}\\
&=
\frac{M_\xi}{2}\mathcal W_{N,r}(t)\\
&\leq
\frac{C_0M_\xi}{2}
\left((\kappa N)^{-1/3}+r^{-1/3}\right).
\end{align*}
This proves \eqref{eq:sg-remainder-bound}.
\end{proof}

\subsection{Proof of Theorem \ref{thm:mainpressure}}

We start with the upper bound, namely we aim to  show that 
\be\label{ubproof}
\limsup_{N\to\infty}P_N
\leq
\Phi_\lambda^r+\frac{C_0M_\xi}{4}r^{-1/3}.
\ee
where $C_0M_{\xi}$ are the same of Lemma \ref{hierachicalconc}. Let
\be
\mathcal D_r
:=
\left\{
p\in\R_+^{Sr}:
p_1^s>0,\quad
p_{\ell+1}^s>p_\ell^s
\text{ for every }s,\ 1\leq\ell<r
\right\}.
\ee

For $(t,p)\in[0,1]\times\mathcal D_r$,  denote the conditional overlap means by
\be
m_\ell^s(t,p)
:=
\E\langle R_{12,s}\rangle_{t,\ell;p},
\qquad 1\leq\ell\leq r,
\ee
where $\langle\,\cdot\, \rangle_{t,\ell;p}$ is the Gibbs measure induced by an interpolating Hamiltonian where the covariance path is held equal to $p$. By \eqref{eq:sg-order},
\be
0\leq m_1^s(t,p)\leq\cdots\leq m_r^s(t,p)
\leq\lambda_{s,N}.
\ee
At fixed $N,r$, the means $m_\ell^s(t,p)$ are continuous in $(t,p)\in[0,1]\times\mathcal D_r$. Indeed, represent $X_N$ by a finite-dimensional standard Gaussian vector $g$, and denote the associated recursion by $F_j^{t,p}$. The marked identity gives
\[
m_\ell^s(t,p)
=\frac1N\E
\left|P_s\nabla_yF_{\ell-1}^{t,p}(Y_{\ell-1};g)\right|^2.
\]
On each compact subset of $[0,1]\times\mathcal D_r$, the covariance square roots vary continuously and are uniformly bounded. The terminal log-partition function has at most linear growth in $(g,y)$ and bounded field derivatives. These properties propagate through the finite recursion. After expressing the fields through standard Gaussian increments, the products of the tilted transition densities are bounded locally by $C\exp(C|g|+C\sum_j|\eta_j|)$, with $C$ depending on the compact set and on $N,r$. This is Gaussian-integrable. Dominated convergence through the recursion and the branch kernels proves the asserted continuity; the continuity of $\sqrt{1-t}$ also includes $t=0,1$. No uniformity in $N,r$ is needed here.

\begin{lemma}
For $x,y\in[0,1]^S$, define the \textbf{secant feedback} as 
\be\label{eq:sg-secant}
c_s(x,y)
:=
\int_0^1
\partial_s\xi\bigl((1-\theta)y+\theta x\bigr)\,d\theta. 
\ee
Then $c$ is nonnegative and preserves coordinatewise ordering in each argument. Moreover,
\be\label{boundsecant}
0\leq c_s(x,y)\leq L_\xi.
\ee
\end{lemma}
\begin{proof} The fundamental theorem of calculus gives
\[
c(x,y)\cdot(x-y)=\xi(x)-\xi(y).
\]
The nonnegative coefficients of $\xi$ (see Remark~\ref{rematkorthant}) implies 
\[
\partial_s\xi(x)\geq0,
\qquad
\partial_{ss'}\xi(x)\geq0,
\qquad x\in[0,1]^S.
\]
the  bound \eqref{boundsecant} follows by \eqref{eq:sg-constants}
\end{proof}

Fix a trial path $q\in\mathcal M_{\lambda}^r$, namely the collection of arrays
\be
0\leq q_1^s\leq\cdots\leq q_r^s\leq\lambda_s,
\qquad 1\leq s\leq S.
\ee
Choose $M\geq\max\{1,L_\xi\}$ and define the \textbf{feedback map} $V:[0,1]\times\mathcal D_r\longrightarrow\mathcal P_M^r$  by
\be\label{eq:feedUbound}
V_\ell(t,p)
:=
c\bigl(m_\ell(t,p),q_\ell\bigr),
\qquad 1\leq\ell\leq r.
\ee
Indeed since  both $m(t,p)$ and $q$ are ordered one has
\be\label{orderedfeeback}
0\leq V_1^s(t,p)\leq\cdots\leq V_r^s(t,p)
\leq L_\xi.
\ee

\begin{lemma}[Existence of a covariance trajectory]
\label{lem:sg-flow}
Fix $\kappa,M>0$ and let
\[
V:[0,1]\times\mathcal D_r\longrightarrow\mathcal P_M^r
\]
be continuous. Then the system
\[
\dot p_\ell^s(t)=V_\ell^s(t,p(t)),
\qquad
p_\ell^s(0)=\kappa\left(1+\frac{\ell}{r}\right)
\]
admits a $C^1$ solution on $[0,1]$. Every solution satisfies
\be\label{pathestimates}
p_1^s(t)\geq\kappa\left(1+\frac1r\right),
\qquad
p_{\ell+1}^s(t)-p_\ell^s(t)\geq\frac{\kappa}{r},
\qquad
p_r^s(t)\leq2\kappa+tM.
\ee
In particular, $v(t):=V(t,p(t))$ is an admissible covariance velocity.
\end{lemma}

\begin{proof}
The initial array belongs to the open set $\mathcal D_r$, so continuity of $V$ allows us to apply Peano's theorem and obtain a local solution. On every interval of existence,
\[
p_\ell^s(t)
=
\kappa\left(1+\frac{\ell}{r}\right)
+\int_0^tV_\ell^s(a,p(a))\,da.
\]
Since $V(t,p)\in\mathcal P_M^r$, its coordinates are nonnegative, nondecreasing in $\ell$, and bounded by $M$. It follows that
\[
p_1^s(t)\geq\kappa\left(1+\frac1r\right),
\]
and, for $1\leq\ell<r$,
\[
p_{\ell+1}^s(t)-p_\ell^s(t)
=
\frac{\kappa}{r}
+\int_0^t
\bigl[V_{\ell+1}^s(a,p(a))-V_\ell^s(a,p(a))\bigr]\,da
\geq\frac{\kappa}{r}.
\]
Moreover,
\[
p_r^s(t)
=
2\kappa+\int_0^tV_r^s(a,p(a))\,da
\leq2\kappa+tM.
\]
For $t\leq1$, these bounds keep the trajectory in a compact subset of $\mathcal D_r$. Also, $|\dot p_\ell^s(t)|\leq M$, so the trajectory has a limit at every finite right endpoint of an interval of existence. If that endpoint is smaller than $1$, Peano's theorem applied at the limiting point extends the solution. Thus a solution exists throughout $[0,1]$. Finally, continuity of $V$ and $p$ implies continuity of $v(t)=V(t,p(t))$, and membership in $\mathcal P_M^r$ gives its admissibility.
\end{proof}

It's important to stress that the above solution is a deterministic trajectory $p(t)$ since  the feedback map $V$  uses the averaged quantities $m_\ell(t,p)$. Furthermore admissibility implies that the concentration estimate in Lemma \ref{hierachicalconc} applies uniformly along the trajectory. \\

Now let $p(t)$ the solution of the above ODE with feedback \eqref{eq:feedUbound},  set $p^s_0(t)=0$ and write
\[
m_\ell(t):=m_\ell(t,p(t)),
\qquad
v_\ell(t):=\dot p_\ell(t)
=c\bigl(m_\ell(t),q_\ell\bigr).
\]
The secant identity gives, level by level,
\[
v_\ell(t)\cdot m_\ell(t)-\xi(m_\ell(t))
=
v_\ell(t)\cdot q_\ell-\xi(q_\ell).
\]
Averaging over the levels yields the exact cancellation
\be\label{eq:sg-upper-cancellation}
\langle v(t),m(t)\rangle^{(r)}-H_r(m(t))
=
\langle v(t),q\rangle^{(r)}-H_r(q).
\ee

We now evaluate the interpolating functional at $t=1$ for this choice of the covariance path. Define the time-averaged velocity array
\be
\bar v_\ell:=\int_0^1v_\ell(t)\,dt\,\qquad 1\leq \ell\leq r.
\ee
It is nonnegative, ordered, and bounded by $L_\xi$. Moreover,
\[
p_\ell(1)
=
\kappa\left(1+\frac{\ell}{r}\right)+\bar v_\ell,
\qquad
\int_0^1\langle v(t),q\rangle^{(r)}\,dt
=
\langle\bar v,q\rangle^{(r)}.
\]
By the factorization of the one-body functional and \eqref{eq:sg-Lipschitz},
\begin{align*}
\varphi_{N,r}(p(1))
&=\Gamma_{\lambda_N}(p(1))\\
&\leq
\Gamma_{\lambda_N}(\bar v)
+\frac12\sum_s\lambda_{s,N}
\frac1r\sum_{\ell=1}^r
\kappa\left(1+\frac{\ell}{r}\right)\\
&\leq\Gamma_{\lambda_N}(\bar v)+\kappa.
\end{align*}
Set
\[
d_N:=|\lambda_N-\lambda|_1.
\]
Since $\gamma(0)=0$, the scalar Lipschitz estimate gives
\[
|\gamma(\bar v^s)|
\leq\frac1{2r}\sum_{\ell=1}^r\bar v_\ell^s
\leq\frac{L_\xi}{2}.
\]
Consequently,
\[
\varphi_{N,r}(p(1))
\leq
\Gamma_\lambda(\bar v)
+\kappa+\frac{L_\xi}{2}d_N.
\]

Introduce the discrete dual functional
\be\label{eq:sg-discrete-Legendre}
\Gamma_r^*(q)
:=
\inf_{w\in\mathcal P^r}
\left\{
-\Gamma_\lambda(w)
-\frac12\langle w,q\rangle^{(r)}
\right\}.
\ee
If $\Gamma_r^*(q)=-\infty$, the upper bound associated with $q$ is trivial. Otherwise, its definition gives
\[
\Gamma_\lambda(\bar v)
\leq
-\Gamma_r^*(q)
-\frac12\langle\bar v,q\rangle^{(r)}.
\]
Therefore,
\be\label{eq:sg-upper-terminal}
\varphi_{N,r}(p(1))
\leq
-\Gamma_r^*(q)
-\frac12\langle\bar v,q\rangle^{(r)}
+\kappa+\frac{L_\xi}{2}d_N.
\ee

Now insert \eqref{eq:sg-upper-cancellation} into the sum rule \eqref{eq:sg-sum-rule}. Using $|e_{N,r}|\leq\kappa$, we obtain
\begin{align*}
P_N
&\leq
\varphi_{N,r}(p(1))
+\frac12\langle\bar v,q\rangle^{(r)}
-\frac12H_r(q)
+\frac12\int_0^1|D_{N,r}(t)|\,dt
+\kappa.
\end{align*}
Applying \eqref{eq:sg-upper-terminal}, the two pairings cancel, giving
\[
P_N
\leq
-\Gamma_r^*(q)-\frac12H_r(q)
+2\kappa+\frac{L_\xi}{2}d_N
+\frac12\int_0^1|D_{N,r}(t)|\,dt.
\]
The concentration Lemma~\ref{hierachicalconc} implies
\[
|D_{N,r}(t)|
\leq
\frac{C_0M_\xi}{2}
\left((\kappa N)^{-1/3}+r^{-1/3}\right),
\]
where $C_0$ is universal. We conclude that
\begin{align}
P_N
&\leq
-\Gamma_r^*(q)-\frac12H_r(q)
+2\kappa+\frac{L_\xi}{2}d_N
\nonumber\\
&\qquad
+\frac{C_0M_\xi}{4}
\left((\kappa N)^{-1/3}+r^{-1/3}\right).
\label{eq:sg-upper-finite}
\end{align}
By \eqref{eq:sg-functional} and \eqref{eq:sg-discrete-Legendre},
\[
-\Gamma_r^*(q)-\frac12H_r(q)
=
\sup_{w\in\mathcal P^r}\Phi_\lambda^r(q,w).
\]
Since $C_0$  is independent of the trial array $q$, taking the infimum over $q\in\mathcal M_\lambda^r$ gives
\begin{align}
P_N
&\leq
\Phi_\lambda^r
+2\kappa+\frac{L_\xi}{2}d_N
\nonumber\\
&\qquad
+\frac{C_0M_\xi}{4}
\left((\kappa N)^{-1/3}+r^{-1/3}\right).
\label{eq:sg-upper-discrete}
\end{align}

There is also a bounded version of this estimate. Set
\[
M_0:=\max\{1,L_\xi\},
\]
and let $A_M^r$ be the value defined in \eqref{eq:trunctedfunctional} below. Since $\bar v\in\mathcal P_{M_0}^r$, the same argument before introducing the dual functional gives
\[
P_N\leq\Phi_\lambda^r(q,\bar v)
+2\kappa+\frac{L_\xi}{2}d_N
+\frac12\int_0^1|D_{N,r}(t)|\,dt.
\]
Taking the supremum over $\mathcal P_{M_0}^r$ and then the infimum over $q\in\mathcal M_\lambda^r$ yields
\begin{align}\label{eq:sg-upper-bounded-discrete}
P_N
&\leq A_{M_0}^r+2\kappa+\frac{L_\xi}{2}d_N
\nonumber\\
&\qquad+\frac{C_0M_\xi}{4}
\left((\kappa N)^{-1/3}+r^{-1/3}\right).
\end{align}
For fixed $r$ and $\kappa$, let $N\to\infty$ and use $d_N\to0$, then let $\kappa\downarrow0$ to obtain the upper bound \eqref{ubproof}.\\

We now prove the lower bound. Fix  $M>0$ and define the truncated  variational functional 
\be\label{eq:trunctedfunctional}
A_M^r
:=
\inf_{m\in\mathcal M_\lambda^r}
\sup_{w\in\mathcal P_M^r}\Phi_\lambda^r(m,w).
\ee
namely the supremum is taken on paths associated to arrays in the compact set $\mathcal P_M^r$ defined in  \eqref{eq:sg-arraysM}.

\begin{proposition}[Regularized lower bound]
\label{prop:sg-lower}
For every $N$, $r\geq2$ and $M,\eta,\kappa>0$,
\begin{align}
P_N
&\geq
A_M^r
-2\kappa-\eta SM^2
-\left(M+\frac{L_\xi}{2}\right)d_N
\nonumber\\
&\qquad
-\frac{C_0M_\xi}{4}
\left((\kappa N)^{-1/3}+r^{-1/3}\right).
\label{eq:sg-lower-finite}
\end{align}
Consequently,
\be\label{eq:lowerbound}
\liminf_{N\to\infty}P_N
\geq
A_M^r-2\kappa-\eta SM^2
-\frac{C_0M_\xi}{4}r^{-1/3}.
\ee
\end{proposition}
\begin{proof}
We first construct a continuous velocity feedback by maximizing a strictly concave regularization of the variational functional. For an array $w$, write
\be
\|w\|_r^2:=\frac1r\sum_{\ell=1}^r|w_\ell|^2.
\ee
For $m\in\mathcal M_{\lambda_N}^r$, define
\[
\Psi_\eta(m)
:=
\operatorname*{argmax}_{w\in\mathcal P_M^r}
\left\{
\Phi_{\lambda_N}^r(m,w)-\eta\|w\|_r^2
\right\}.
\]
Here $\Psi_\eta$ also depends on $N,r,M$. The set $\mathcal P_M^r$ is compact and convex. By \eqref{eq:sg-concavity}, the function $w\mapsto\Phi_{\lambda_N}^r(m,w)$ is concave. Since $\eta>0$, the penalized objective is strictly concave and therefore has a unique maximizer. Its joint continuity in $(m,w)$ and compactness of $\mathcal P_M^r$ imply that $m\mapsto\Psi_\eta(m)$ is continuous.

Moreover, since $\|w\|_r^2\leq SM^2$ on $\mathcal P_M^r$, maximality gives
\be\label{eq:sg-approx-maximizer}
\Phi_{\lambda_N}^r(m,\Psi_\eta(m))
\geq
\sup_{w\in\mathcal P_M^r}
\Phi_{\lambda_N}^r(m,w)-\eta SM^2.
\ee

For a covariance path $p$, let $m(t,p)$ denote the array of conditional overlap means in \eqref{eq:sg-conditional-means}. Choose
\be
V(t,p):=\Psi_\eta(m(t,p))
\ee
and consider the ODE \be
\dot p_\ell^s(t)=V_\ell^s(t,p(t)),
\qquad
p_\ell^s(0)=\kappa\left(1+\frac{\ell}{r}\right)
\ee
By definition of $\Psi_\eta$, the feedback $V(t,p)$ takes values in $\mathcal P_M^r$. It is continuous by continuity of $\Psi_\eta$ and of the conditional overlap means $m(t,p)$. Lemma~\ref{lem:sg-flow} therefore gives a solution on $[0,1]$ satisfying \eqref{pathestimates} which implies that  the concentration estimate of Theorem \ref{concentrationhiersarchy}  applies uniformly along this trajectory. Now let $p(t)$ the solution of the above ODE,  set $p^s_0(t)=0$ and write
\[
m(t):=m(t,p(t)),
\qquad
v(t):=\dot p(t)=\Psi_\eta(m(t)),
\qquad
\bar v:=\int_0^1v(t)\,dt.
\]
Since $\mathcal P_M^r$ is convex, $\bar v\in\mathcal P_M^r$, and
\[
p_\ell(1)
=
\kappa\left(1+\frac{\ell}{r}\right)+\bar v_\ell.
\]

The factorization of the one-body functional and \eqref{eq:sg-Lipschitz} imply
\[
\varphi_{N,r}(p(1))
=
\Gamma_{\lambda_N}(p(1))
\geq\Gamma_{\lambda_N}(\bar v)-\kappa.
\]
Concavity of $\Gamma_{\lambda_N}$ gives
\[
\Gamma_{\lambda_N}(\bar v)
\geq
\int_0^1\Gamma_{\lambda_N}(v(t))\,dt.
\]
Indeed, this follows first for finite convex combinations and then for the time integral by continuity. Consequently,
\be\label{eq:sg-lower-terminal}
\varphi_{N,r}(p(1))
\geq
\int_0^1\Gamma_{\lambda_N}(v(t))\,dt-\kappa.
\ee

Combining \eqref{eq:sg-lower-terminal} with \eqref{eq:sg-sum-rule} and $|e_{N,r}|\leq\kappa$, we obtain
\begin{align*}
P_N
&\geq
\int_0^1
\left[
\Gamma_{\lambda_N}(v(t))
+\frac12\langle v(t),m(t)\rangle^{(r)}
-\frac12H_r(m(t))
\right]dt -2\kappa-\frac12\int_0^1|D_{N,r}(t)|\,dt\\
&=
\int_0^1
\Phi_{\lambda_N}^r(m(t),v(t))\,dt
-2\kappa-\frac12\int_0^1|D_{N,r}(t)|\,dt.
\end{align*}
By \eqref{eq:sg-approx-maximizer} and $m(t)\in\mathcal M_{\lambda_N}^r$,
\begin{align}
P_N
\geq
\inf_{m\in\mathcal M_{\lambda_N}^r}
\sup_{w\in\mathcal P_M^r}\Phi_{\lambda_N}^r(m,w)-2\kappa -\eta S M^2
-\frac12\int_0^1|D_{N,r}(t)|\,dt.
\label{eq:sg-lower-before-proportions}
\end{align}

Comparing the last line with \eqref{eq:trunctedfunctional} one needs to replace $\lambda_N$ with $\lambda$. We are going to show that the difference is indeed small in $N$. For $m\in\mathcal M_{\lambda_N}^r$, define $\widetilde m_\ell^s:=\min\{m_\ell^s,\lambda_s\}. $ Then $\widetilde m\in\mathcal M_\lambda^r$ and
\be
\frac1r\sum_{\ell=1}^r
|m_\ell-\widetilde m_\ell|_1\leq d_N.
\ee
For $w\in\mathcal P_M^r$, the scalar Lipschitz estimate and $\gamma(0)=0$ give $|\gamma(w^s)|\leq M/2$. Thus  by definition \eqref{eq:Gammarho} one gets
\[
|\Gamma_{\lambda_N}(w)-\Gamma_\lambda(w)|
\leq\frac M2d_N.
\]
The pairing and covariance terms satisfy
\[
\left|
\frac12\langle w,m-\widetilde m\rangle^{(r)}
\right|
\leq\frac M2d_N,
\qquad
\frac12|H_r(m)-H_r(\widetilde m)|
\leq\frac{L_\xi}{2}d_N.
\]
It follows that
\[
\Phi_{\lambda_N}^r(m,w)
\geq
\Phi_\lambda^r(\widetilde m,w)
-\left(M+\frac{L_\xi}{2}\right)d_N.
\]
Taking the supremum over $w$ and the infimum over $m$ yields
\[
\inf_{m\in\mathcal M_{\lambda_N}^r}
\sup_{w\in\mathcal P_M^r}\Phi_{\lambda_N}^r(m,w)
\geq
A_M^r-\left(M+\frac{L_\xi}{2}\right)d_N.
\]
Finally, the concentration estimate gives
\[
\frac12\int_0^1|D_{N,r}(t)|\,dt
\leq
\frac{C_0M_\xi}{4}
\left((\kappa N)^{-1/3}+r^{-1/3}\right).
\]
Substitution into \eqref{eq:sg-lower-before-proportions} proves \eqref{eq:sg-lower-finite}.
\end{proof}

For fixed $r$ and $M$, sending $\kappa,\eta\to0^+$ in \eqref{eq:lowerbound} gives
\[
\liminf_{N\to\infty}P_N
\geq
A_M^r-\frac{C_0M_\xi}{4}r^{-1/3}.
\]

It remains to remove the velocity cutoff $M$. Set
\[
A_\infty^r
:=
\inf_{m\in\mathcal M_\lambda^r}
\sup_{p\in\mathcal P^r}\Phi_\lambda^r(m,p).
\]
Since $\mathcal P_M^r\subseteq\mathcal P_{M'}^r$ for $M\leq M'$, we have
\[
A_M^r\leq A_{M'}^r\leq A_\infty^r.
\]

\begin{lemma}[Removing the cutoff]\label{lem:sg-cutoff}
For every fixed $r\geq2$,
\[
A_M^r\uparrow A_\infty^r
\qquad\text{as }M\to\infty.
\]
\end{lemma}

\begin{proof}
By monotonicity, the limit
\[
A^r:=\lim_{M\to\infty}A_M^r
\]
exists and satisfies $A^r\leq A_\infty^r$. Moreover,
\[
-\frac12\xi(\lambda)
\leq A_M^r\leq A_\infty^r\leq0.
\]
Indeed, the lower bound follows by testing the supremum at $p=0$, while the upper bound follows by testing the infimum at $m=0$ and using $\Gamma_\lambda(p)\leq0$ and $\Gamma_\lambda(0)=0$.

For each integer $n\geq1$, choose $m_n\in\mathcal M_\lambda^r$ such that
\[
\sup_{p\in\mathcal P_n^r}\Phi_\lambda^r(m_n,p)
\leq A_n^r+\frac1n.
\]
The set $\mathcal M_\lambda^r$ is a closed and bounded subset of $\R^{Sr}$, hence compact. After passing to a subsequence,
\[
m_n\longrightarrow m_*
\quad\text{in }\R^{Sr},
\qquad m_*\in\mathcal M_\lambda^r.
\]

Fix any $p\in\mathcal P^r$. Since $p$ is a finite array, its entries are bounded, and therefore $p\in\mathcal P_n^r$ for all sufficiently large $n$. For these $n$,
\[
\Phi_\lambda^r(m_n,p)\leq A_n^r+\frac1n.
\]
The function $m\mapsto\Phi_\lambda^r(m,p)$ is continuous for fixed $p$. Passing to the limit yields
\[
\Phi_\lambda^r(m_*,p)\leq A^r.
\]
Since $p\in\mathcal P^r$ was arbitrary,
\[
A_\infty^r
\leq
\sup_{p\in\mathcal P^r}\Phi_\lambda^r(m_*,p)
\leq A^r.
\]
Together with $A^r\leq A_\infty^r$, this proves the claim.
\end{proof}

Letting $M\to\infty$ in the lower bound and applying Lemma~\ref{lem:sg-cutoff}, we conclude that
\be\liminf_{N\to\infty}P_N
\geq
A_\infty^r-\frac{C_0M_\xi}{4}r^{-1/3}.
\ee
which gives the lower bound in Theorem \ref{thm:mainpressure}.

\subsection{Proof of Corollary \ref{corollary1}}

Set
\[
A:=\inf_{m\in\mathcal M_\lambda}\sup_{p\in\mathcal P}
\Phi_\lambda(m,p).
\]
We first prove that $\Phi_\lambda^r\to A$ as $r\to\infty$.  For $\ell=1,\ldots,r$, define the cells
\be
I_\ell^r
:=
\left[\frac{\ell-1}{r},\frac{\ell}{r}\right).
\ee
For $m\in\mathcal M_\lambda$, define the lower step approximation componentwise by
\[
m^{-,r,s}(u)
:=
\sum_{\ell=1}^r
\left(
\operatorname*{ess\,inf}_{v\in I_\ell^r}m^s(v)
\right)\mathds{1}_{I_\ell^r}(u),
\qquad u\in[0,1),\quad 1\leq s\leq S.
\]
Then $m^{-,r}\in\mathcal M_\lambda^r$, $m^{-,r}\leq m$ almost everywhere, and
\[
\|m-m^{-,r}\|_{L^1}\leq\frac1r\sum_s\lambda_s=\frac1r.
\]
Nonnegativity of $p$ and the Lipschitz bound for $\xi$ imply
\[
\Phi_\lambda^r(m^{-,r},p)
\leq\Phi_\lambda(m,p)+\frac{L_\xi}{2r},
\qquad p\in\mathcal P^r.
\]
Taking the supremum over $\mathcal P^r\subseteq\mathcal P$ and then the infimum over $m$ gives
\be\label{eq:quantititativecorollary}
\Phi_\lambda^r\leq A+\frac{L_\xi}{2r}.
\ee

For the reverse inequality, choose $r_j\to\infty$ realizing $\liminf_r\Phi_\lambda^r$ and $m_j\in\mathcal M_\lambda^{r_j}$ such that
\[
\sup_{p\in\mathcal P^{r_j}}\Phi_\lambda^{r_j}(m_j,p)
\leq\Phi_\lambda^{r_j}+\frac1j.
\]
The variational values are bounded between $-\xi(\lambda)/2$ and $0$, by testing at $p=0$ and $m=0$, respectively, using $\Gamma_\lambda(0)=0$ and $\Gamma_\lambda(p)\leq0$. By Helly's theorem and boundedness, after passing to a subsequence, $m_j\to m_*$ in $L^1$, with $m_*\in\mathcal M_\lambda$. For any bounded $p\in\mathcal P$, let $p^{[r_j]}$ be its cell-average step approximation:
\[
p^{[r_j]}(u):=
r_j\int_{(\ell-1)/r_j}^{\ell/r_j}p(v)\,dv,
\qquad \frac{\ell-1}{r_j}\leq u<\frac\ell{r_j}.
\]
Then $p^{[r_j]}\in\mathcal P^{r_j}$, $p^{[r_j]}\to p$ in $L^1$, and $\|p^{[r_j]}\|_\infty\leq\|p\|_\infty$. The Lipschitz estimates and $m_j\to m_*$ imply
\[
\Phi_\lambda(m_*,p)
=\lim_j\Phi_\lambda^{r_j}(m_j,p^{[r_j]})
\leq\liminf_r\Phi_\lambda^r.
\]
Applying this inequality to $p\wedge M$ and sending $M\to\infty$ extends it to every $p\in\mathcal P$ by $L^1$ continuity. Consequently,
\[
A\leq\sup_{p\in\mathcal P}\Phi_\lambda(m_*,p)
\leq\liminf_r\Phi_\lambda^r.
\]
Thus $\Phi_\lambda^r\to A$. Finally, let $r\to\infty$ in \eqref{eq:ULbounds}. Since its constant is independent of $r$,
\[
A\leq\liminf_{N\to\infty}P_N
\leq\limsup_{N\to\infty}P_N\leq A,
\]
which proves \eqref{eq:corollary1}.\\

For the second claim recall that $M_0=\max\{1,L_\xi\}$ and  set $C_\xi:=C_0M_\xi/4$. Combining \eqref{eq:sg-upper-bounded-discrete} with \eqref{eq:sg-lower-finite} at $M=M_0$, and sending $N\to\infty$ followed by $\kappa,\eta\downarrow0$, gives
\be\label{eq:sg-bounded-fixed-r}
A_{M_0}^r-C_\xi r^{-1/3}
\leq\liminf_NP_N\leq\limsup_NP_N
\leq A_{M_0}^r+C_\xi r^{-1/3}.
\ee
Thus a fixed cutoff suffices for the finite-hierarchy approximation. Hence for $\mathcal P_{M_0}:=\{p\in\mathcal P:p^s\leq M_0\}$, the cell-average and compactness argument in the proof of the corollary also gives
\[
\lim_{r\to\infty}A_{M_0}^r
=\inf_{m\in\mathcal M_\lambda}
\sup_{p\in\mathcal P_{M_0}}\Phi_\lambda(m,p).
\]
By \eqref{eq:sg-bounded-fixed-r} and the corollary, this limit equals the unbounded variational value.

\subsection{Proof of Theorem \ref{cor:sg-quantitative}}
Inserting \eqref{eq:quantititativecorollary}into \eqref{eq:sg-upper-discrete} and let $r\to\infty$ at fixed $N,\kappa$ one obtains
\[
P_N\leq A+2\kappa+\frac{L_\xi}{2}d_N
+C_\xi(\kappa N)^{-1/3}.
\]
Since we already  know that $P_N\to A$, \eqref{eq:sg-bounded-fixed-r} implies $A_{M_0}^r\geq A-C_\xi r^{-1/3}$. Use this in \eqref{eq:sg-lower-finite} with $M=M_0$, then let $r\to\infty$ and $\eta\downarrow0$:
\[
P_N\geq A-2\kappa
-\left(M_0+\frac{L_\xi}{2}\right)d_N
-C_\xi(\kappa N)^{-1/3}.
\]
Choose $\kappa=N^{-1/4}$, for which $(\kappa N)^{-1/3}=N^{-1/4}$ and the proof is complete.

\subsection{Proof of Proposition \ref{peop:slices}}\label{sec:proof-slices}
\begin{proof}
Species-preserving permutations act transitively on each slice and preserve the joint law of the interaction, the Gaussian node fields, and the observables $L_{\ell,s}$. Theorem~\ref{concentrationhiersarchy} therefore gives the same uniform defect bound \eqref{eq:sg-remainder-bound}, and the calculation of \eqref{eq:sg-sum-rule} applies with the spin sum restricted to the slice. The marked identity gives the same ordering \eqref{eq:sg-order} of the conditional means.

Write $x_N=m_{N,\mathbf k_N}$, $d_N=|\lambda_N-\lambda|_1$, and $M_0=\max\{1,L_\xi\}$. For each fixed $r,K$, with the original weights $2^{-N}$ on the slice, \cite[Corollary~7.6]{BM26} gives
\[
\varepsilon_{N,r}^{\mathrm{sl}}(K)
:=\sup_{\mathbf k}\sup_{p\in\mathcal P_K^r}
\left|\varphi_{N,\mathbf k,r}^{\mathrm{sl}}(p)
-\Gamma_{\lambda_N,m_{N,\mathbf k}}^{\mathrm{sl}}(p)\right|
\longrightarrow0.
\]
The limiting one-body functional is concave in $p$, satisfies \eqref{eq:sg-Lipschitz}, and is jointly continuous in the magnetizations and bounded covariance arrays \cite[Proposition~6.10 and Corollary~6.11]{BM26}. Define the truncated value by
\[
A_M^{r,\mathrm{sl}}(x)
:=\inf_{q\in\mathcal M_\lambda^r}\sup_{w\in\mathcal P_M^r}
\left\{\Gamma_{\lambda,x}^{\mathrm{sl}}(w)
+\frac12\langle w,q\rangle^{(r)}-\frac12H_r(q)\right\}.
\]
It is continuous in $x$ by compactness.

Apply the secant construction leading to \eqref{eq:sg-upper-bounded-discrete}. For the lower bound use the regularized maximizer of Proposition~\ref{prop:sg-lower} with $\Gamma_{\lambda_N,x_N}^{\mathrm{sl}}$ in the objective. The respective terminal errors are $\varepsilon_{N,r}^{\mathrm{sl}}(2\kappa+M_0)$ and $\varepsilon_{N,r}^{\mathrm{sl}}(2\kappa+M)$. In the lower bound the endpoint replacement precedes the Jensen step in \eqref{eq:sg-lower-terminal}. The species-proportion comparison has an extra cost of at most $(\log 2)d_N$, since $\gamma_x^{\mathrm{sl}}(0)=-I(x)$, where $I(x)=\frac{1+x}{2}\log(1+x)+\frac{1-x}{2}\log(1-x)$ lies in $[0,\log 2]$, with $0\log 0=0$.

Taking $N\to\infty$ and then $\kappa,\eta\downarrow0$ in these two estimates gives, for fixed $r,M$ and $C=C_0M_\xi/4$,
\[
A_M^{r,\mathrm{sl}}(m)-Cr^{-1/3}
\leq\liminf_N P_{N,\mathbf k_N}
\leq\limsup_N P_{N,\mathbf k_N}
\leq A_{M_0}^{r,\mathrm{sl}}(m)+Cr^{-1/3}.
\]
The compactness argument of Lemma~\ref{lem:sg-cutoff} applies to $A_M^{r,\mathrm{sl}}$, with lower bound $-\sum_s\lambda_s I(m_s)-\xi(\lambda)/2$ obtained by testing at $w=0$. Sending $M\to\infty$ gives the lower bound in \eqref{eq:sg-slice-finite-r}, and $A_{M_0}^{r,\mathrm{sl}}\leq\Phi_r^{\mathrm{slice}}$ gives the upper bound. The gap vanishes as $r\to\infty$, which yields the sequencewise pressure limit and then the limit of $\Phi_r^{\mathrm{slice}}$.

Every $x\in[-1,1]^S$ is the limit of a sequence of admissible magnetizations. Taking $M=M_0$ in the displayed bounds for each such sequence gives $\sup_x|A_{M_0}^{r,\mathrm{sl}}(x)-\Phi^{\mathrm{slice}}(x)|\leq Cr^{-1/3}$. This proves continuity of $\Phi^{\mathrm{slice}}$. If uniform convergence over the slices failed, a subsequence of slices with error bounded away from zero would have a further subsequence with convergent magnetizations, by compactness of $[-1,1]^S$. Sequencewise convergence and continuity of $\Phi^{\mathrm{slice}}$ along that subsequence give a contradiction.
\end{proof}

\subsection{Proof of Proposition \ref{prop:sg-ising-spherical}}\label{sec:proof-ising-spherical}
\begin{proof}
Replace the terminal spin sum by integration against $\rho_N$. The fixed species norms $|P_s\sigma|^2=N_s$ and affinity of the interaction in the Gaussian disorder allow the use of Theorem~\ref{concentrationhiersarchy}. Its conditional-mean invariance follows from the transitive action of $\{-1,1\}^{N_1}\times O(N_2)$. Indeed, $(\varepsilon,O)$ acts on the spin pair by $(D_\varepsilon\sigma^{(1)},O\sigma^{(2)})$, on the coupling matrix by $g\mapsto D_\varepsilon gO^{\mathsf T}$, and on the corresponding field coordinates by the same spin transformations. These transformations preserve the joint law and $L_{\ell,s}$. The marked two-replica identity again gives the ordering \eqref{eq:sg-order}, and the recursion remains continuous in the covariance arrays by compactness of the spin space. Thus \eqref{eq:sg-sum-rule} and the uniform defect estimate \eqref{eq:sg-remainder-bound} carry over.

The terminal pressure factorizes over the two species as
\[
\varphi_{N,r}^{\mathrm{IS}}(p)
=\lambda_{1,N}\gamma_{\mathrm I}(p^1)+\lambda_{2,N}\gamma_{\mathrm S,N_2}(p^2),
\]
where $\gamma_{\mathrm S,n}$ is the finite-$n$ expression defining $\gamma_{\mathrm S}$. The field derivative computation uses only the fixed species norms and gives the common $L^1$ Lipschitz bound for the finite-size and limiting one-body terms. Pointwise convergence and compactness of $\mathcal P_K^r$ therefore give
\[
\varepsilon_{N,r}^{\mathrm{IS}}(K)
:=\sup_{p\in\mathcal P_K^r}
\left|\varphi_{N,r}^{\mathrm{IS}}(p)-\Gamma_{\lambda_N}^{\mathrm{IS}}(p)\right|
\longrightarrow0
\qquad\text{for each fixed }r,K.
\]

Use the upper-bound secant feedback \eqref{eq:feedUbound}, which here is $\frac{\beta^2}{2}(m_\ell^2+q_\ell^2,m_\ell^1+q_\ell^1)$ at level $\ell$. For the lower bound use the regularized maximizing feedback of Proposition~\ref{prop:sg-lower} with the concave functional $\Gamma_{\lambda_N}^{\mathrm{IS}}$. The terminal estimates \eqref{eq:sg-upper-terminal} and \eqref{eq:sg-lower-terminal} each acquire an error bounded by $\varepsilon_{N,r}^{\mathrm{IS}}(2\kappa+M_0)$ and $\varepsilon_{N,r}^{\mathrm{IS}}(2\kappa+M)$, respectively, with $M_0=\max\{1,L_\xi\}$. In the lower estimate apply Jensen's inequality after the endpoint replacement. The species-proportion comparison uses the common Lipschitz bound and $\gamma_{\mathrm I}(0)=\gamma_{\mathrm S}(0)=0$, as in the main proof. Take $N\to\infty$ at fixed $r$ and cutoffs, remove the regularizations, and send $M\to\infty$ by the compactness argument of Lemma~\ref{lem:sg-cutoff}. The discretization argument for Corollary~\ref{corollary1} then gives \eqref{eq:ising-spherical-formula} as $r\to\infty$.
\end{proof}

\subsection{Proof of Proposition \ref{prop:sg-ms-pressure}}\label{sec:proof-multiscale}
\begin{proof}
Choose a partition $0=a_0<a_1<\cdots<a_r=1$ containing all physical mass parameters and set
\[
b_\ell:=a_\ell-a_{\ell-1},\qquad
\delta:=\max_\ell b_\ell,\qquad
B_\ell:=B(u)\quad(a_{\ell-1}\leq u<a_\ell).
\]
Write $\mathcal P^a,\mathcal M_\rho^a$ for the corresponding step-path spaces, and $\mathcal P_M^a=\{w\in\mathcal P^a:w_\ell^s\leq M\}$. The pairing, norm, and covariance average used below are
\[
\langle w,m\rangle_a=\sum_\ell b_\ell w_\ell\cdot m_\ell,\qquad
\|w\|_a^2=\sum_\ell b_\ell|w_\ell|^2,\qquad
H_a(m)=\sum_\ell b_\ell m_\ell^{\mathsf T}B_\ell m_\ell.
\]
Use the refined cascade for the interaction and the auxiliary Gaussian field. Inserted levels have zero interaction increments, so the recursion \eqref{RPCrecursion} leaves $P_N^{\mathrm{ms}}$ unchanged. In \eqref{eq:sg-interpolation} replace $X_N(\sigma)$ by the leaf-dependent interaction $X_N(\sigma,\alpha)$ and $\xi(\lambda_N)$ by $\lambda_N^{\mathsf T}B_*\lambda_N$. Use
\be\label{eq:sg-ms-feedback}
p_\ell^s(t)=\kappa(1+a_{\ell-1})+\int_0^t v_\ell^s(u)\,du,
\qquad p_0^s(t)=0.
\ee
The Peano argument in Lemma~\ref{lem:sg-flow} with these initial data gives a global trajectory for each continuous bounded ordered feedback in $\mathcal P_M^a$. Indeed, $p_1^s\geq\kappa$, $p_{\ell+1}^s-p_\ell^s\geq\kappa b_\ell$, and $p_r^s\leq2\kappa+tM$, keeping the trajectory in a compact subset of $\mathcal D_r$.

The interaction increments are affine in the Gaussian marks revealed along the refined hierarchy, with no quenched root interaction. Hence the curvature condition of Theorem~\ref{concentrationhiersarchy} holds with $\chi=0$, and simultaneous coordinate spin flips give the conditional-mean invariance as in Lemma~\ref{hierachicalconc}. The increment bounds above give \eqref{covbound}. By Proposition~\ref{prop:RPC-two-marks}, $L_{12}=\ell$ has mass $b_\ell$, and the corresponding conditional overlap means $m_\ell(t,p)$ are the branch averages at depth $\ell-1$. Their ordering follows by martingale orthogonality and their continuity by the finite Gaussian recursion. Denoting the annealed average conditional on $L_{12}=\ell$ by $\E\langle\cdot\rangle_{t,\ell}$, we have
\be\label{eq:sg-ms-concentration}
\mathcal W_{N,a}:=\sum_\ell b_\ell\E\big\langle|R_{12}-m_\ell(t)|^2\big\rangle_{t,\ell}
\leq C_0\bigl((\kappa N)^{-1/3}+\delta^{1/3}\bigr).
\ee

In the Gaussian integration by parts of Lemma~\ref{lem:sumrule}, the interaction covariance at level $\ell$ is $NR_{12}^{\mathsf T}B_\ell R_{12}$. The endpoint estimates are the same, using $p_r^s(0)\leq2\kappa$. This gives
\begin{align}\label{eq:sg-ms-sum-rule}
P_N^{\mathrm{ms}}
&=\Gamma_{\lambda_N}(p(1))
+\frac12\int_0^1\bigl(\langle v(t),m(t)\rangle_a-H_a(m(t))-D_{N,a}(t)\bigr)\,dt
\nonumber\\
&\quad+e_{N,a},
\qquad |e_{N,a}|\leq\kappa,
\end{align}
where $D_{N,a}(t)=\sum_\ell b_\ell\E\langle(R_{12}-m_\ell(t))^{\mathsf T}B_\ell(R_{12}-m_\ell(t))\rangle_{t,\ell}$. By \eqref{eq:sg-ms-concentration},
\be\label{eq:sg-ms-error}
\frac12\int_0^1|D_{N,a}(t)|\,dt
\leq E_{N,a}(\kappa):=\frac{C_0M_B}{2}\bigl((\kappa N)^{-1/3}+\delta^{1/3}\bigr).
\ee

Let $A_\lambda^a$ and $A_{\lambda,M}^a$ denote the inf--sup values of $\Phi_\lambda^{\mathrm{ms}}$ on $\mathcal M_\lambda^a\times\mathcal P^a$ and $\mathcal M_\lambda^a\times\mathcal P_M^a$, respectively. For the upper bound, fix $q\in\mathcal M_\lambda^a$ and use $v_\ell=B_\ell(m_\ell+q_\ell)$. It is bounded by $L_B$ and ordered because both $B_\ell$ and $m_\ell+q_\ell$ are entrywise nonnegative and nondecreasing. By symmetry of $B_\ell$, $\langle v,m-q\rangle_a=H_a(m)-H_a(q)$, the weighted counterpart of \eqref{eq:sg-upper-cancellation}. With $\bar v=\int_0^1 v(t)\,dt$ and $d_N=|\lambda_N-\lambda|_1$, the endpoint bound is $\Gamma_{\lambda_N}(p(1))\leq\Gamma_\lambda(\bar v)+\kappa+(L_B/2)d_N$, as in \eqref{eq:sg-upper-terminal} before dualizing. Thus \eqref{eq:sg-ms-sum-rule} gives the upper bound upon taking the supremum over $\bar v$ and the infimum over $q$.

For the lower bound, use the regularized feedback of Proposition~\ref{prop:sg-lower} by maximizing $\Phi_{\lambda_N}^{\mathrm{ms}}(m,w)-\eta\|w\|_a^2$ on $\mathcal P_M^a$. The positive weights preserve strict concavity and $\|w\|_a^2\leq SM^2$, giving the same approximate maximality estimate \eqref{eq:sg-approx-maximizer}. The Jensen estimate \eqref{eq:sg-lower-terminal} applies directly. In the clipping argument of \eqref{eq:sg-lower-before-proportions}, the weighted clipping cost for $m$ is still at most $d_N$, and the uniform covariance Lipschitz constant is $L_B$. The two estimates are therefore
\begin{align}
P_N^{\mathrm{ms}}
&\leq A_\lambda^a+2\kappa+\frac{L_B}{2}d_N+E_{N,a}(\kappa),\label{eq:sg-ms-upper}\\
P_N^{\mathrm{ms}}
&\geq A_{\lambda,M}^a-2\kappa-\eta SM^2
-\left(M+\frac{L_B}{2}\right)d_N-E_{N,a}(\kappa).\label{eq:sg-ms-lower}
\end{align}

At fixed $a$, send $N\to\infty$ followed by $\kappa,\eta\downarrow0$. The compactness argument of Lemma~\ref{lem:sg-cutoff} gives $A_{\lambda,M}^a\uparrow A_\lambda^a$, so the asymptotic upper and lower bounds differ from $A_\lambda^a$ by at most $C_0M_B\delta^{1/3}/2$. The discretization argument of Corollary~\ref{corollary1} applies to these partitions. The lower cellwise approximation of $m$ has $L^1$ error at most $\delta$, giving $A_\lambda^a\leq A_\lambda^{\mathrm{ms}}+L_B\delta/2$. For the reverse inequality, take a Helly limit of near-minimizing overlap paths along a sequence realizing the liminf and test against cell averages of a fixed bounded covariance path. Their $L^1$ convergence and the uniform Lipschitz bound on $\xi(u,\cdot)$ permit passage to the limit. Truncating a general covariance path extends the comparison by $L^1$ continuity. Thus $A_\lambda^a\to A_\lambda^{\mathrm{ms}}$, and sending $\delta\to0$ proves \eqref{eq:sg-ms-limit}.
\end{proof}

\section{Conclusions}\label{sec:conclusions}
We have shown that the pressure of mean-field multispecies spin glasses can be computed by interpolation alone, whether the covariance is convex or not. The proof remains within the framework created by Guerra: the interacting system is compared with a one-body system carrying his hierarchical field, and the only new freedom is that the covariance of this field adapts to the system along the interpolation.

It is instructive to compare this scheme with our recent works \cite{CCGMUpperBounds26,CCMST26}. There the upper bound was obtained with the same secant velocity, but the control of the overlap required perturbations inducing the Ghirlanda--Guerra identities, and the estimates had to hold at the parameters selected by the adaptive path. Here no perturbation is needed. Guerra's field itself supplies the ultrametric hierarchy and the ordered conditional means in \eqref{eq:sg-order}, and the Brascamp--Lieb mechanism of \cite{AL26,BM26}, implemented through the branch Markov recursion, shows that the overlap concentrates around these means, level by level, uniformly along every admissible path. This uniformity is what makes the lower bound accessible: the velocity can be chosen as a regularized maximizer of the variational functional, and the argument is closed by the concavity of the one-body functional.

The upper bound admits a simple reading. The secant velocity defines a characteristic of a transport equation, and along this trajectory the difference between the enriched pressure and an affine function determined by the trial path evolves only through the overlap defect. This is in the spirit of Guerra's sum rules for the Sherrington--Kirkpatrick model \cite{Gue01}, with the remainder now controlled in size rather than in sign. The transport interpretation also connects with earlier formulations
of interpolation for associative neural networks
\cite{AgliariEtAlGuerra20,AgliariEtAlTransport21}.

Finally, Proposition~\ref{prop:sg-ising-spherical} supplies the fixed-radius input for an interpolation proof of the pressure of the Hopfield model with Gaussian patterns, through the radial Laplace principle of \cite{CCM26letter}. 

\appendix

\section{Hierarchical fields and overlap concentration}\label{sec:appendix}

\subsection{Guerra's field}\label{sec:guerrafield}
The main tool of modern  spin glass theory  is a construction due to F.Guerra \cite{Gue03}. Applications go beyond multispecies spin glass models like \eqref{eq:sg-covariance} so we  review this construction in a general setting (see also \cite{Pan13}). \\
Let $\varnothing\ne\Omega_N\subseteq\{-1,1\}^N$ and let $H(\sigma;g)$ be finite for every $\sigma\in\Omega_N$, almost surely. The matrices below are deterministic and independent of $g$.

\begin{definition}[Multiscale pressure]\label{def:multiscalepressure}
Let $ A_0,\ldots,A_{r-1}\in\R^{N\times N}$ be deterministic symmetric positive semidefinite matrices. Fix $r\geq2$ and $0=a_0<a_1<\cdots<a_{r-1}<a_r=1$. Define
\[
F_{r-1}(y;g):=\log\left[
2^{-N}\sum_{\sigma\in\Omega_N}e^{H(\sigma;g)+y\cdot\sigma}\right],
\]
and, for $\ell=r-1,\ldots,1$,
\be\label{eq:general-field-recursion}
F_{\ell-1}(y;g):=\frac1{a_\ell}\log\int
 e^{a_\ell F_\ell(z;g)}\,\mathcal N(y,A_\ell)(dz).
\ee
Set
\be\label{eq:multipresure}
P_N(g):=\frac1N\int F_0(y;g)\,\mathcal N(0,A_0)(dy),
\qquad P_N:=\E_gP_N(g),
\ee
assuming $\E_g|P_N(g)|<\infty$.
\end{definition}

\begin{remark}The finite spin space and the bound $|\sigma|=\sqrt N$ imply finiteness of the Gaussian integrals at every fixed $g$. Hence one can rewrite $P_N(g)$  using Ruelle probability cascades (see Proposition~\ref{RPCintegration}) gives
\be\label{eq:RPCguerra}
P_N(g)=\frac1N\E_{\nu,\eta}
\log\sum_\alpha\nu_\alpha e^{F_{r-1}(z_\alpha;g)}.
\ee
\end{remark}

The recursion in $P_N(g)$ determines a probability measure on $(\R^N)^r\times\Omega_N$:

\begin{definition}[Multiscale measure]
Conditionally on $g$, construct $(Y_0,\ldots,Y_{r-1},\sigma)$ as follows. First, sample the root field according to
\be
\mathbb P(Y_0\in dy_0\mid g)
=
\mathcal N(0,A_0)(dy_0).
\ee
For $\ell=1,\ldots,r-1$, sample the successive fields using the transition kernels
\be\label{eq:selected-branch-kernel}
K_\ell^g(y,dz)
:=
\exp\left(
a_\ell[F_\ell(z;g)-F_{\ell-1}(y;g)]
\right)\mathcal N(y,A_\ell)(dz).
\ee
Thus
\be\label{eq:kernel}
\mathbb P(Y_\ell\in dz\mid g,Y_0,\ldots,Y_{\ell-1})
=
K_\ell^g(Y_{\ell-1},dz).
\ee
Each kernel is normalized because \eqref{eq:general-field-recursion} gives
\be\label{eq:normalization}
\int_{\R^N}K_\ell^g(y,dz)=1.
\ee
Hence $(Y_\ell)_{\ell=0}^{r-1}$  is  a Markov chain, conditionally on $g$.\\
Finally, conditionally on the field history, sample $\sigma$ from the spin  Gibbs distribution
\be
\mathbb P(\sigma\mid g,Y_0,\ldots,Y_{r-1})
=
\pi_{g,Y_{r-1}}(\sigma),
\ee
where
\be\label{eq:terminalGibss}
\pi_{g,y}(\sigma)
:=
2^{-N}
\exp\left(
H(\sigma;g)+y\cdot\sigma-F_{r-1}(y;g)
\right),
\qquad \sigma\in\Omega_N.
\ee
The  joint law is
\begin{align}\label{eq:multisclemeasure}
\mathbb P(
Y_0\in dy_0,\ldots,Y_{r-1}\in dy_{r-1},
\sigma\mid g)
=
\mathcal N(0,A_0)(dy_0)
\prod_{\ell=1}^{r-1}
K_\ell^g(y_{\ell-1},dy_\ell)\,
\pi_{g,y_{r-1}}(\sigma).
\end{align}
We call this the multiscale measure associated to $P_N(g)$.
\end{definition}
\begin{remark}
Averages with respect to the multiscale measure admit an equivalent RPC representation by Proposition~\ref{prop:RPC-single-mark}. Take an RPC on $\N^{r-1}$ with mass parameters $a_1,\ldots,a_{r-1}$ and its Gaussian branch fields $(z_{\alpha|_\ell})_{0\leq\ell\leq r-1}$. Set
\[
Z_\alpha(g):=e^{F_{r-1}(z_\alpha;g)},
\qquad
\widetilde\nu_\alpha(g)
:=
\frac{\nu_\alpha Z_\alpha(g)}
{\sum_\beta\nu_\beta Z_\beta(g)}.
\]
Then, for every bounded measurable $f:(\R^N)^r\times\Omega_N\to\R$,
\begin{align*}
&\E\bigl[
f(Y_0,\ldots,Y_{r-1},\sigma)\mid g
\bigr]\\
&\quad=
\E_{\nu,\eta}\left[
\sum_{\alpha\in\N^{r-1}}
\widetilde\nu_\alpha(g)
\sum_{\tau\in\Omega_N}
\pi_{g,z_\alpha}(\tau)\,
f(z_{\alpha|_0},\ldots,z_{\alpha|_{r-1}},\tau)
\right].
\end{align*}
Here $\E_{\nu,\eta}$ averages over the cascade and its Gaussian marks, with $g$ fixed.
\end{remark}

We are mainly interested in the average value of function of two \textbf{replicas}, namely two independent samples from the spin Gibbs distribution.  

\begin{definition}[$\ell$-level replica average ]\label{def:replicaaverage} Set
\be
\mathcal G_\ell:=\sigma(g,Y_0,\ldots,Y_\ell).
\ee
For $0\leq\ell\leq r-1$ and $\tau\in\Omega_N$, let
\begin{align}
\pi_\ell(\tau)
&:=
\mathbb P(\sigma=\tau\mid\mathcal G_\ell)
=
\E[
\pi_{g,Y_{r-1}}(\tau)\mid\mathcal G_\ell]
\nonumber\\
&=
\int_{(\R^N)^{r-1-\ell}}
\pi_{g,y_{r-1}}(\tau)
\prod_{j=\ell+1}^{r-1}
K_j^g(y_{j-1},dy_j),
\qquad y_\ell=Y_\ell.
\end{align}
At $\ell=r-1$, the integral is absent and
\[
\pi_{r-1}(\tau)=\pi_{g,Y_{r-1}}(\tau).
\]
For a bounded function $f:\Omega_N\times\Omega_N\to\R$, define
\be\label{eq:lreplica}
\langle f\rangle_\ell
:=
\sum_{\tau,\tau'\in\Omega_N}
f(\tau,\tau')\pi_\ell(\tau)\pi_\ell(\tau').
\ee
We also define the disorder-averaged replica expectation at level $\ell$ by
\be\label{eq:Guerra}
\E_{\mathrm{Guerra}}^{(\ell)}[f]
:=
\E\langle f\rangle_\ell.
\ee
Here the outer expectation is taken over the joint law of $g$ and the common branch history $(Y_0,\ldots,Y_\ell)$. Since $\pi_\ell$ depends on this history only through $(g,Y_\ell)$, it equivalently suffices to average over the joint law of $(g,Y_\ell)$.
\end{definition}

\begin{remark}
The expectation $\E_{\mathrm{Guerra}}^{(\ell)}$ has the following probabilistic interpretation. First sample $g$ and generate one Markov branch $(Y_0,\ldots,Y_\ell)$. Conditionally on its history $\mathcal G_\ell$, generate two independent continuations, each using the transition kernels
\[
K_{\ell+1}^g,\ldots,K_{r-1}^g.
\]
Thus the two paths share their fields through depth $\ell$, while their continuations are independent conditionally on $\mathcal G_\ell$.

At the terminal fields $Y_{r-1}^1$ and $Y_{r-1}^2$, sample the spins independently, conditionally on $g$ and both field paths, according to $\pi_{g,Y_{r-1}^1}$ and $\pi_{g,Y_{r-1}^2}$. After integrating out the continuations,
\[
\mathbb P_{\mathrm{Guerra}}^{(\ell)}
(\sigma^1=\tau,\sigma^2=\tau'\mid\mathcal G_\ell)
=
\pi_\ell(\tau)\pi_\ell(\tau').
\]
Consequently,
\[
\E_{\mathrm{Guerra}}^{(\ell)}
[f(\sigma^1,\sigma^2)]
=
\E\sum_{\tau,\tau'\in\Omega_N}
f(\tau,\tau')\pi_\ell(\tau)\pi_\ell(\tau').
\]
For $\ell=r-1$, there are no continuations: the two spins are sampled independently from the same terminal Gibbs distribution.
\end{remark}

\subsection{The Ruelle probability cascade}\label{sec:RPC}

All the machinery in Guerra's construction can be expressed using a single probabilistic object in a larger space: Ruelle probabilistic cascades (RPC). The latter  can be viewed as a class of random measures on a countable set that retains the ultrametric structure of a genealogical tree. They have been introduced at the  beginning of spin glass theory in \cite{Ruelle87} as a representation of the thermodynamical limit of the Generalized Random Energy Model \cite{Derrida88}.  Started with the work \cite{ASS03,Bolthasen,PT07} and finally thanks to the Panchenko's ultrametric Theorem \cite{PanchenkoUltrametricity13}, they became a universal object for the representation of the solution of mean field spin glasses. Here we recall the main definitions and basic properties and we refer to the monograph \cite{Pan13} for the details.\\
Let $K\geq1$ and set
\[
\mathcal A_K:=\bigcup_{k=0}^K\N^k,
\qquad \N^0=\{\varnothing\}.
\]
For $\alpha=(n_1,\ldots,n_K)\in\N^K$, write $\alpha|_k=(n_1,\ldots,n_k)$ and $\alpha|_0=\varnothing$. The common-prefix depth of two leaves is
\be\label{dwedge}
\alpha\wedge\beta
:=\max\{0\leq k\leq K:\alpha|_k=\beta|_k\}.
\ee
Fix a non decreasing sequence 
\be\label{eq:zetaseq}
0=a_0<a_1<\cdots<a_K<a_{K+1}=1.
\ee
called mass parameters. At each vertex $\gamma$ of depth $k<K$, independently, let $(u_{\gamma n})_{n\geq1}$ be the decreasingly ordered points of a Poisson point process on $(0,\infty)$ with intensity
\be\label{eq:intensityRPC}
x^{-1-a_{k+1}}\,dx.
\ee
For $\alpha\in\N^K$, set
\[
w_\alpha:=\prod_{k=1}^K u_{\alpha|_k},
\qquad
\nu_\alpha:=\frac{w_\alpha}{\sum_\beta w_\beta}.
\]
The denominator is almost surely finite and strictly positive. The random probability measure $(\nu_\alpha)$ is the RPC with parameters $(a_k)$; see \cite{Pan13,PT07}.

\begin{proposition}[Multiplicative invariance]\label{pro:RPCinvariance}
Let $(u_n)$ have intensity $x^{-1-a}\,dx$, where $0<a<1$, and attach independent marks $\omega_n$ with law $\mu$. For a positive measurable $V$ with $0<\int V^a\,d\mu<\infty$, set $c=(\int V^a\,d\mu)^{1/a}$. The marked point process $(u_nV(\omega_n)/c,\omega_n)$ has intensity
\[
x^{-1-a}\,dx\,\frac{V(\omega)^a}{c^a}\,\mu(d\omega).
\]
In particular, after decreasing reordering, $(u_nV(\omega_n)/c)_n$ has the same law as $(u_n)_n$, and its marks are independent with the displayed tilted law.
\end{proposition}

Attach i.i.d. marks $(\omega_\gamma)_{\gamma\in\mathcal A_K}$, independent of the cascade, with law $\mu$ on a Euclidean space $E$. Write $\boldsymbol\omega_\alpha=(\omega_{\alpha|_0},\ldots, \omega_{\alpha|_K})$.

\begin{proposition}[RPC integration]\label{RPCintegration}
Let $X_K:E^{K+1}\to\R$ satisfy $\E|X_K|<\infty$ and $\E e^{a_KX_K}<\infty$ under $\mu^{\otimes(K+1)}$. For $k=K,\ldots,1$, define
\be\label{RPCrecursion}
X_{k-1}(y_0,\ldots,y_{k-1})
:=\frac1{a_k}\log\int_E
 e^{a_kX_k(y_0,\ldots,y_{k-1},z)}\,\mu(dz).
\ee
Then
\be\label{RPC:finalstep}
X_{-1}:=\int_E X_0(y_0)\,\mu(dy_0)
=\E\log\sum_{\alpha\in\N^K}
\nu_\alpha e^{X_K(\boldsymbol\omega_\alpha)}.
\ee
\end{proposition}
This is the standard cascade integration identity, obtained by iterating Proposition~\ref{pro:RPCinvariance}; see \cite{Pan13,PT07}.

\subsubsection{Marked replica identities}\label{sec:Markedprocess}

Conditionally on $(\nu,\omega)$ i.e. the  cascade $(\nu_{\alpha})$ and marks $(\omega_\gamma)_{\gamma\in\mathcal A_K}$, one can view at  $X_K(\boldsymbol\omega_\alpha)$ as a Hamiltonian function
\be
\N^K\ni\alpha\mapsto H_{\alpha}:= X_K(\boldsymbol\omega_\alpha).
\ee
Hence $H_{\alpha}$ induces an exponential tilting of  weights $\nu_{\alpha}$ :
\be\label{eq:tilded RPC}
\widetilde\nu_\alpha
:=\frac{\nu_\alpha e^{H_{\alpha}}}
{\sum_\beta\nu_\beta e^{H_{\beta}}}.
\ee
In other words \eqref{RPC:finalstep} is the generating functional of $\E_{\nu,\omega} \sum_{\alpha}\widetilde{\nu_{\alpha}}(\cdot)$.

Conditionally on $(\nu,\omega)$ sample a leaf $A\in\N^K$ according to
\[
\mathbb P\bigl(A=\alpha\mid\nu,\omega\bigr)
=\widetilde\nu_\alpha.
\]
Define the \textbf{selected marked prefix} at depth $k$ by
\be
\widetilde Y_k
:=
(\omega_{A|_0},\ldots,\omega_{A|_k})
\in E^{k+1},
\qquad 0\leq k\leq K.
\ee
In particular, $\widetilde Y_K=\boldsymbol\omega_A$. The randomness of this process includes both the environment $(\nu,\omega)$ and the selection of $A$. 

The following propositions corresponds to Theorem~6, Theorem~7 in \cite {PT07}.

\begin{proposition}[Single-replica marked identity]
\label{prop:RPC-single-mark}
Define  the normalized tilts
\be\label{eq:RPC-mark-tilt}
W_k(y_0,\ldots,y_k)
:=e^{a_k[X_k(y_0,\ldots,y_k)-X_{k-1}(y_0,\ldots,y_{k-1})]},
\qquad \int_E W_k(y,z)\,\mu(dz)=1.
\ee
For every bounded measurable $f:E^{K+1}\to\R$,
\begin{align}\label{eq:RPC-single-mark}
\E f(\widetilde Y_K)
&=\E\sum_\alpha\widetilde\nu_\alpha
f(\boldsymbol\omega_\alpha)
\nonumber\\
&=\int_{E^{K+1}} f(y_0,\ldots,y_K)
\prod_{k=1}^K W_k(y_0,\ldots,y_k)
\prod_{k=0}^K\mu(dy_k).
\end{align}
Under this joint law, $(\widetilde Y_k)_{k=0}^K$ is a Markov chain on the successive prefix spaces $E^{k+1}$. Its root mark has law $\mu$, and its transition kernels are
\[
\mathsf K_k(y,B)
:=
\int_E\mathds{1}_B(y,z)\,W_k(y,z)\,\mu(dz),
\qquad
y\in E^k,\quad B\subseteq E^{k+1}\text{ Borel},
\]
for $1\leq k\leq K$. Equivalently,
\[
\mathbb P\bigl(
\widetilde Y_k\in B
\mid\widetilde Y_0,\ldots,\widetilde Y_{k-1}
\bigr)
=
\mathsf K_k(\widetilde Y_{k-1},B)
\qquad\text{almost surely}.
\]
\end{proposition}
\begin{proposition}[Two-replica marked identity]\label{prop:RPC-two-marks}
Conditionally on the cascade and marks, sample two leaves $A^1,A^2\in\N^K$ independently with probabilities $(\widetilde\nu_\alpha)$:
\[
\mathbb P(A^1=\alpha,A^2=\beta\mid\nu,\omega)
=
\widetilde\nu_\alpha\widetilde\nu_\beta.
\]
For $b=1,2$, define their selected marked prefixes by
\[
\widetilde Y_k^b
:=
(\omega_{A^b|_0},\ldots,\omega_{A^b|_k}),
\qquad 0\leq k\leq K.
\]

For every bounded measurable $\Phi:E^{K+1}\times E^{K+1}\to\R$ and $0\leq j\leq K$,
\begin{align}\label{eq:RPC-two-marks}
\E\left[
\mathds{1}_{\{A^1\wedge A^2=j\}}
\Phi(\widetilde Y_K^1,\widetilde Y_K^2)
\right]=
\E\sum_{\alpha,\beta}
\widetilde\nu_\alpha\widetilde\nu_\beta
\mathds{1}_{\{\alpha\wedge\beta=j\}}
\Phi(\boldsymbol\omega_\alpha,\boldsymbol\omega_\beta)=
(a_{j+1}-a_j)\,
\E_{\mathrm{Guerra}}^{(j)}[\Phi].
\end{align}
Here $\E_{\mathrm{Guerra}}^{(j)}$ is defined by constructing two prefix processes $(\widehat Y_k^1,\widehat Y_k^2)_{k=0}^K$ as follows:
\begin{enumerate}
\item Sample $\omega_0\sim\mu$ and set $\widehat Y_0^1=\widehat Y_0^2=(\omega_0)$.
\item For $k=1,\ldots,j$, make one common transition using $\mathsf K_k$, so that $\widehat Y_k^1=\widehat Y_k^2$.
\item Conditionally on the common prefix at depth $j$, generate two independent continuations, each using $\mathsf K_{j+1},\ldots,\mathsf K_K$.
\end{enumerate}
We then set
\[
\E_{\mathrm{Guerra}}^{(j)}[\Phi]
:=
\E\left[
\Phi(\widehat Y_K^1,\widehat Y_K^2)
\right].
\]

Equivalently, let $\E_0^{(j)}$ denote expectation under the reference law of two mark paths $\boldsymbol\omega^b=(\omega_0^b,\ldots,\omega_K^b)$, $b=1,2$, constructed as follows:
\[
\omega_k^1=\omega_k^2=\omega_k,
\qquad 0\leq k\leq j,
\]
where $\omega_0,\ldots,\omega_j$ are independent with law $\mu$. All marks $\omega_k^b$ with $k>j$ are independent with law $\mu$, and independent of the shared marks. Writing
\[
W_k^b:=W_k(\omega_0^b,\ldots,\omega_k^b),
\qquad b=1,2,
\]
we have
\[
\E_{\mathrm{Guerra}}^{(j)}[\Phi]
=
\E_0^{(j)}
\left[
\Phi(\boldsymbol\omega^1,\boldsymbol\omega^2)
\prod_{k=1}^j W_k^1
\prod_{k=j+1}^K W_k^1W_k^2
\right].
\]
Each tilt $W$ appears once along the common ancestry and separately on each continuation.
\end{proposition}

\subsubsection{Gaussian fields and RPC}\label{RPCGauss}\label{M}
Take $K=r-1$. Let $A_0,\ldots,A_{r-1}$ be deterministic positive semidefinite $N\times N$ matrices and $(\eta_\gamma)_{\gamma\in\mathcal A_{r-1}}$ independent $\mathcal N(0,I_N)$ vectors, independent of the RPC and $g$. Set
\[
z_{\alpha|_\ell}:=\sum_{k=0}^\ell A_k^{1/2}\eta_{\alpha|_k},
\qquad 0\leq\ell\leq r-1,
\qquad z_\alpha:=z_{\alpha|_{r-1}}.
\]
Then, with $L(\alpha,\beta)=1+\alpha\wedge\beta$,
\[
\E[z_\alpha z_\beta^{\mathsf T}]
=\sum_{k=0}^{L(\alpha,\beta)-1}A_k.
\]
In particular, if $A_k=\operatorname{diag}(p_{k+1}^{s(i)}-p_k^{s(i)})$ with $p_0^s=0$, this covariance is $\operatorname{diag}(p_{L(\alpha,\beta)}^{s(i)})$. The scalar version, for $0=q_0\leq q_1\leq\cdots\leq q_r$, is
\be\label{eq:GaussRPC}
g_\alpha(q):=\sum_{\ell=0}^{r-1}
\sqrt{q_{\ell+1}-q_\ell}\,\eta_{\alpha|_\ell},
\qquad
\E[g_\alpha(q)g_\beta(q)]=q_{L(\alpha,\beta)}.
\ee
In both constructions the root increment is shared by all leaves.

\subsection{Hierarchical concentration}

In this section we assume a multispecies structure in the sense of \eqref{eq:multispeciesstrucure}. We are interested in  the properties of the $\ell$- replica average of the $s$-overlap:
\[
R_{12,s}(\sigma^1,\sigma^2)=\frac{1}{N}\sum_{i\in I_s}\sigma^1_i\sigma^2_i\,,\qquad  (\sigma^1,\sigma^2)\in\Omega_N\times \Omega_N.
\]
In particular  we will show  that the presence of Guerra's field    induce concentration with respect to the multiscale measure, for large $N$ and $r$,  of $R_{12,s}$. Concentration holds for a large class of interacting Hamiltonians $H(\sigma;g)$. Its constant is uniform in the upper magnitudes of the covariance matrices $A_0,\ldots,A_{r-1}$ in Definition~\ref{def:multiscalepressure}, provided the lower increment bound and conditional-mean invariance assumption stated below hold. For the randomness of $H(\sigma;g)$ we will assume that the  vector  $g$ has a positive density with  potential $V_{\mathrm{int}}$, namely
\be
\mathbb P(g\in dg)\propto e^{-V_{\mathrm{int}}(g)}dg
\ee
Keeping  in mind the notation of Appendix~\ref{sec:guerrafield}we start with the following:

\begin{definition}[Law induced by a multiscale measure]
We define a  probability measure
\be
\gamma(d\Gamma)
=
\frac1{Z_{\mathrm{ref}}}
e^{-V_{\mathrm{ref}}(\Gamma)}\,d\Gamma,
\qquad
\Gamma=(g,y_0,\ldots,y_{r-1})\in\R^d\times\prod_{\ell=0}^{r-1}\R^N,
\ee
where
\be\label{eq:refpotential}
V_{\mathrm{ref}}(\Gamma)
=
V_{\mathrm{int}}(g)
+
V_{\mathrm{fields}}(y_0,\ldots,y_{r-1}),
\ee
and
\be
V_{\mathrm{fields}}(y_0,\ldots,y_{r-1})
=
\frac12y_0^{\mathsf T}A_0^{-1}y_0
+
\frac12\sum_{\ell=1}^{r-1}
(y_\ell-y_{\ell-1})^{\mathsf T}
A_\ell^{-1}
(y_\ell-y_{\ell-1}).
\ee
Here $A_0$ and every $A_\ell$ are assumed positive definite. Denote by  $\mathscr{Y}=(g,Y_0\ldots,Y_{r-1})$ then the  pair $(\mathscr{Y},\sigma)$ has a joint law 
\be\label{eq:measurelogconc}
\mathbb P(\mathscr Y\in d\Gamma,\sigma=\tau)
=
\frac{e^{-\Phi_\tau(\Gamma)}}
{\displaystyle \sum_{\tau'}\int_{\R^{d+rN}}
e^{-\Phi_{\tau'}(\Gamma')}\,d\Gamma'}\,d\Gamma,
\ee
where
\be
\Phi_\tau(\Gamma)
=
V_{\mathrm{ref}}(\Gamma)
-H(\tau;g)-y_{r-1}\cdot\tau
+\sum_{j=0}^{r-1}(a_{j+1}-a_j)F_j(y_j;g).
\ee
for every $\tau\in\Omega_N$ and  $\Gamma\in\R^d\times \prod_{\ell=0}^{r-1}\R^N$.\\
We denote by $\E[\,\cdot \mid \sigma=\tau]$ the expectation w.r.t the conditional measure  at given $\tau\in\Omega_N$.
\end{definition}

\begin{definition}[Spin field]
For each $0\leq\ell\leq r-1$ and $s\leq S$ let
\be
M_\ell:=\nabla_yF_\ell(Y_\ell;g),
\qquad
L_{\ell,s}
:=
\lambda_{s,N}
-\frac1N|P_s(\sigma-M_\ell)|^2.
\ee
where  $P_s$ denote the coordinate projection onto species $s$:
\be
P_s:=\operatorname{diag}
\bigl(\mathds{1}_{\{i\in I_s\}}\bigr)_{i=1}^N.
\ee
\end{definition}

For the concentration result we also allow compact spin spaces, nonuniform masses, and interaction marks along the hierarchy. Precisely, let $\Omega_N\subseteq\R^N$ be compact and let $\rho_N$ be a nonzero finite reference measure supported on it, with
\[
|P_s\sigma|^2=N_s\quad\text{on its support},
\qquad \sum_sN_s=N.
\]
The Ising case corresponds to $\rho_N=2^{-N}\sum_{\sigma\in\Omega_N}\delta_\sigma$. Under the reference law, let $g=(g_0,\ldots,g_{r-1})$, where $g_0\in\R^{d_0}$ has density proportional to $e^{-V_{\mathrm{int}}(g_0)}$, and $g_\ell\in\R^{d_\ell}$, $1\leq\ell<r$, are independent standard Gaussian vectors, independent of $g_0$. Zero dimensions are allowed; write $d:=\sum_{\ell=0}^{r-1}d_\ell$ for the total disorder dimension. Consider
\be\label{eq:concentration-marked-interaction}
H(\sigma;g)
=H_0(\sigma;g_0)+\sum_{\ell=1}^{r-1}g_\ell\cdot v_\ell(\sigma),
\ee
where $v_\ell$ is continuous, and $H_0$ and its first two $g_0$-derivatives are jointly continuous in $(\sigma,g_0)$. For a finite Ising space, only the stated $C^2$ regularity in $g_0$ is needed.

Replace the terminal spin sum by integration against $\rho_N$, and integrate each new interaction mark together with the field:
\begin{align}\label{eq:joint-mark-field-recursion}
F_{r-1}(y;g)
&:=\log\int_{\Omega_N}e^{H(\sigma;g)+y\cdot\sigma}
\,\rho_N(d\sigma),\nonumber\\
F_{\ell-1}(y;g_{\leq\ell-1})
&:=\frac1{a_\ell}\log\int
e^{a_\ell F_\ell(z;g_{\leq\ell-1},h)}
\,\mathcal N(0,I_{d_\ell})(dh)\,
\mathcal N(y,A_\ell)(dz).
\end{align}
Here $g_{\leq\ell}=(g_0,\ldots,g_\ell)$, and $F_\ell(y;g)$ abbreviates the function of $g_{\leq\ell}$, extended independently of the future marks. The defining integrals are finite by compactness and the affine Gaussian increments; assume the root-averaged pressure is integrable. The joint transition kernel is
\begin{align}\label{eq:joint-selected-branch-kernel}
\mathbf K_\ell(g_{\leq\ell-1},y;dh,dz)
&:=e^{a_\ell[F_\ell(z;g_{\leq\ell-1},h)
-F_{\ell-1}(y;g_{\leq\ell-1})]}
\nonumber\\
&\qquad\times\mathcal N(0,I_{d_\ell})(dh)
\,\mathcal N(y,A_\ell)(dz).
\end{align}
Sample $g_0$ from its reference law, $Y_0$ independently from $\mathcal N(0,A_0)$, then $(g_\ell,Y_\ell)$ using $\mathbf K_\ell$, and finally sample the spin from the terminal Gibbs law relative to $\rho_N$. Set
\[
\mathcal G_\ell:=\sigma(g_{\leq\ell},Y_0,\ldots,Y_\ell).
\]
The replica average is integration against two conditionally independent copies of $\mathbb P(\sigma\in\cdot\mid\mathcal G_\ell)$.

In this setting the conditional density of the marks and fields given the sampled spin has the same potential as \eqref{eq:measurelogconc}, with
\begin{align}\label{eq:general-conditional-potential}
V_{\mathrm{ref}}(\Gamma)
&=V_{\mathrm{int}}(g_0)+\frac12\sum_{\ell=1}^{r-1}|g_\ell|^2
+V_{\mathrm{fields}}(y_0,\ldots,y_{r-1}),\nonumber\\
\Phi_\tau(\Gamma)
&=V_{\mathrm{ref}}(\Gamma)-H(\tau;g)-y_{r-1}\cdot\tau
+\sum_{\ell=0}^{r-1}(a_{\ell+1}-a_\ell)F_\ell(y_\ell;g).
\end{align}
The joint spin law is interpreted relative to $\rho_N$ instead of counting measure. The ordinary quenched model is recovered by taking $g_0=g$ and $d_\ell=0$ for $\ell\geq1$; then the recursion and kernels are exactly those defined above.

The key result we are going to prove is the following:

\begin{theorem}[Hierarchy-averaged overlap concentration]\label{concentrationhiersarchy}
In the preceding setting, let $0=a_0<a_1<\cdots<a_{r-1}<a_r=1$ and put
\[
b_\ell:=a_\ell-a_{\ell-1},\qquad
\delta:=\max_{1\leq\ell\leq r}b_\ell.
\]
Assume, for some $\kappa>0$,
\be\label{covbound}
A_0\succeq\kappa b_1I_N,
\qquad A_\ell\succeq\kappa b_\ell I_N,
\quad1\leq\ell\leq r-1.
\ee
Suppose $V_{\mathrm{int}}$ and every $H_0(\tau;\cdot)$ are finite and $C^2$, and some $\chi\in C^2(\R^{d_0})$ satisfies
\be\label{eq:curvaturecondition}
-\nabla_{g_0}^2\chi(g_0)
\preceq\nabla_{g_0}^2H_0(\tau;g_0)
\preceq\nabla_{g_0}^2V_{\mathrm{int}}(g_0)
-\nabla_{g_0}^2\chi(g_0)
\ee
for all $g_0$ and $\tau\in\Omega_N$. Assume also that, for every $\ell,s$,
\be\label{eq:transitivegroup}
\E[L_{\ell,s}\mid\sigma=\tau]
\quad\text{does not depend on }\tau,
\quad\rho_N\text{-almost everywhere}.
\ee
Set
\[
\overline R_{\ell,s}:=\E\langle R_{12,s}\rangle_\ell,
\qquad
V_{\ell,s}:=\E\langle(R_{12,s}-\overline R_{\ell,s})^2\rangle_\ell,
\qquad
\mathcal W_{N,r}:=\sum_{\ell=0}^{r-1}b_{\ell+1}\sum_sV_{\ell,s}.
\]
Then, for every integer $1\leq k\leq r$,
\[
\mathcal W_{N,r}\leq\frac{26}{k}
+\frac{20k^2}{\kappa N}+40k^2\delta.
\]
Consequently, for a universal constant $C_0$,
\[
\mathcal W_{N,r}\leq
C_0\bigl((\kappa N)^{-1/3}+\delta^{1/3}\bigr).
\]
For equally spaced masses, $b_\ell=\delta=1/r$, this is the stated equal-level estimate used in the main proof.
\end{theorem}

\begin{proof}
We start with the following:

\begin{lemma}[Log-concave condition]
Under \eqref{eq:curvaturecondition}, the functions
\be
\widehat F_\ell(\Gamma):=F_\ell(y_\ell;g)+\chi(g_0)\,,
\qquad
R_\tau(\Gamma):=V_{\mathrm{ref}}(\Gamma)-H(\tau;g)-\chi(g_0)
\ee
are convex. Hence $\Phi_\tau$ is convex and the conditional measure \eqref{eq:measurelogconc} at given $\tau\in \Omega_N$ is log-concave.
\end{lemma}
\begin{proof}
The upper curvature bound, the Gaussian reference potentials of the additional marks, and convexity of $V_{\mathrm{fields}}$ imply convexity of $R_\tau$. The lower bound makes $H_0(\sigma;g_0)+\chi(g_0)$ convex in $g_0$. Since the remaining interaction terms are affine in their marks, $H(\sigma;g)+\chi(g_0)$ is jointly convex in all disorder variables. The terminal log-partition function plus $\chi(g_0)$ is therefore jointly convex in $(g,y)$. Adding $\chi(g_0)$ commutes with every step of \eqref{eq:joint-mark-field-recursion}. Use the same new interaction mark and Gaussian field increment at two endpoints, and apply Hölder's inequality to preserve convexity at each backward step. Finally,
\be\label{eq:potential-convex-decomposition}
\Phi_\tau=R_\tau-y_{r-1}\cdot\tau
+\sum_{\ell=0}^{r-1}b_{\ell+1}\widehat F_\ell
\ee
is convex, because the weights are nonnegative and sum to one. Compactness, the locally uniform $C^2$ regularity, and Gaussian exponential integrability justify differentiating the recursion. The conditional law is interpreted using \eqref{eq:general-conditional-potential} and the reference measure $\rho_N$ when the spin space is not discrete.
\end{proof}

\begin{proposition}[Spin field derivatives and martingale]\label{prop:gradientrecursion}
Set $\mathcal G_\ell:=\sigma(g_{\leq\ell},Y_0,\ldots,Y_\ell)$ and
\be\label{eq:spinvecresponse}
M_\ell:=\nabla_yF_\ell(Y_\ell;g),\qquad
H_\ell:=\nabla_y^2F_\ell(Y_\ell;g)
\ee
The process $(M_\ell)$ is a bounded martingale and $M_\ell=\E[\sigma\mid\mathcal G_\ell]$. For $1\leq\ell\leq r-1$,
\be\label{recursionmell}
\nabla_yF_{\ell-1}(y;g_{\leq\ell-1})
=\int\nabla_zF_\ell(z;g_{\leq\ell-1},h)
\,\mathbf K_\ell(g_{\leq\ell-1},y;dh,dz),
\ee
and, evaluated along the selected branch,
\be\label{eq:hessian-recursion}
H_{\ell-1}=\E[H_\ell\mid\mathcal G_{\ell-1}]
+a_\ell\operatorname{Cov}(M_\ell\mid\mathcal G_{\ell-1}).
\ee
\end{proposition}
\begin{proof}
Differentiate \eqref{eq:joint-mark-field-recursion} after writing $z=y+A_\ell^{1/2}\eta$, with $\eta$ and the new interaction mark held fixed. A second derivative gives the tilted average of the next Hessian plus $a_\ell$ times the covariance of the next gradient. The terminal gradient and Hessian are the spin mean and covariance. Backward induction and the tower property prove the assertions. Differentiation is justified by the bounded spin coordinates and Gaussian exponential integrability.
\end{proof}

The process $(M_\ell)$ is a key quantity because its direct relation with overlap averages 
\be
\E\langle R_{12,s}\rangle_\ell
=\frac1N\E|P_sM_\ell|^2,
\ee
and martingale orthogonality gives
\[
\E\langle R_{12,s}\rangle_\ell
-\E\langle R_{12,s}\rangle_{\ell-1}
=\frac1N\E|P_s(M_\ell-M_{\ell-1})|^2\geq0.
\]
The two-replica marked identity identifies these branch averages with the separation-level averages used in the main proof.

\begin{lemma}[Correlation--response identity]
Set $C_\ell:=\operatorname{Cov}(\sigma\mid\mathcal G_\ell)$. For $0\leq\ell\leq r-1$,
\be\label{eq:discrete-response}
H_\ell=a_{\ell+1}C_\ell
+\sum_{j=\ell+1}^{r-1}b_{j+1}
\E[C_j\mid\mathcal G_\ell],
\ee
and
\be\label{eq:discrete-response-bounds}
a_{\ell+1}C_\ell\preceq H_\ell\preceq C_\ell\preceq NI_N.
\ee
\end{lemma}
\begin{proof}
Since $M_\ell=\E[\sigma\mid\mathcal G_\ell]$, conditional variance decomposition gives
\[
C_{\ell-1}=\E[C_\ell\mid\mathcal G_{\ell-1}]
+\operatorname{Cov}(M_\ell\mid\mathcal G_{\ell-1}).
\]
Combining this with \eqref{eq:hessian-recursion} and $H_{r-1}=C_{r-1}$ proves \eqref{eq:discrete-response} by backward induction. The same variance decomposition gives $\E[C_j\mid\mathcal G_\ell]\preceq C_\ell$ for $j\geq\ell$; the coefficients in \eqref{eq:discrete-response} sum to one. Finally, $\operatorname{tr}C_\ell=N-|M_\ell|^2\leq N$.
\end{proof}

\begin{lemma}[Trace estimate]\label{lem:discrete-response-energy}
Under \eqref{covbound},
\be\label{eq:discrete-response-energy}
\sum_{\ell=0}^{r-1}b_{\ell+1}\E\operatorname{tr}(H_\ell^2)
\leq\frac N\kappa+2\delta N^2.
\ee
\end{lemma}
\begin{proof}
Fix $1\leq\ell\leq r-1$ and condition on $\mathcal G_{\ell-1}$. Write $y=Y_{\ell-1}$, $Z=Y_\ell$, $A=A_\ell$, $a=a_\ell$, and $H=H_{\ell-1}$. All covariances in this paragraph are under the joint kernel $\mathbf K_\ell$, with the past held fixed. Gaussian integration by parts in the field variable gives $\E Z=y+aAM_{\ell-1}$. The score with respect to $y$ is $A^{-1}(z-y)-aM_{\ell-1}$. Differentiating the mean identities yields
\[
\operatorname{Cov}(M_\ell,Z)=HA,
\qquad \operatorname{Cov}(Z)=A+aAHA.
\]
The covariance of $M_\ell-\operatorname{Cov}(M_\ell,Z) \operatorname{Cov}(Z)^{-1}Z$ is nonnegative. Consequently,
\[
\operatorname{Cov}(M_\ell\mid\mathcal G_{\ell-1})
\succeq H(A^{-1}+aH)^{-1}H
\succeq\frac{\kappa b_\ell}{1+a\kappa b_\ell N}H^2,
\]
where \eqref{covbound} and $H\preceq NI_N$ were used. Taking traces gives
\[
b_\ell\E\operatorname{tr}(H_{\ell-1}^2)
\leq\left(\frac1\kappa+a_\ell b_\ell N\right)
\E|M_\ell-M_{\ell-1}|^2.
\]
Sum over $\ell=1,\ldots,r-1$ and use martingale orthogonality, $a_\ell b_\ell\leq\delta$, and $|M_\ell|^2\leq N$. The sum through level $r-2$ is at most $N/\kappa+\delta N^2$. The terminal term is bounded by $b_r\operatorname{tr}(H_{r-1}^2)\leq\delta N^2$, which proves the claim.
\end{proof}

\begin{lemma}[Conditional overlap estimates]
Define
\be
C_{\ell,ss}:=P_sC_\ell P_s,\quad H_{\ell,ss}:=P_sH_\ell P_s.
\ee
For every $\ell,s$,
\be\label{eq:discrete-V-bound}
V_{\ell,s}\leq\frac1{N^2}\E\operatorname{tr}(C_{\ell,ss}^2)
+\operatorname{Var}(L_{\ell,s}).
\ee
If $G_\ell:=N^{-1}\E|M_\ell|^2$, then, for $0\leq i<j\leq r-1$,
\be\label{eq:discrete-gain-increments}
\sum_s\E|L_{j,s}-L_{i,s}|^2\leq16(G_j-G_i).
\ee
\end{lemma}
\begin{proof}
Set $S_{\ell,s}=N^{-1}|P_sM_\ell|^2$. For two conditionally independent spins with law $\pi_\ell$, write $\theta^a=P_s(\sigma^a-M_\ell)$. They are conditionally centered with covariance $C_{\ell,ss}$, and
\[
N(R_{12,s}-S_{\ell,s})
=P_sM_\ell\cdot\theta^1+P_sM_\ell\cdot\theta^2+\theta^1\cdot\theta^2.
\]
The three terms are conditionally uncorrelated. Thus
\begin{align*}
V_{\ell,s}
&=\frac1{N^2}\E\bigl[
\operatorname{tr}(C_{\ell,ss}^2)+2M_\ell^{\mathsf T}C_{\ell,ss}M_\ell\bigr]
+\operatorname{Var}(S_{\ell,s}),\\
\operatorname{Var}(L_{\ell,s})
&=\frac4{N^2}\E[M_\ell^{\mathsf T}C_{\ell,ss}M_\ell]
+\operatorname{Var}(S_{\ell,s}).
\end{align*}
This proves \eqref{eq:discrete-V-bound}. Furthermore,
\[
L_{j,s}-L_{i,s}
=\frac1N P_s(M_j-M_i)\cdot P_s(2\sigma-M_j-M_i).
\]
The second factor has squared norm at most $16|I_s|$. Cauchy--Schwarz, summation over $s$, and martingale orthogonality prove \eqref{eq:discrete-gain-increments}.
\end{proof}

\begin{lemma}[Brascamp--Lieb estimate]
For arbitrary real coefficients $c_0,\ldots,c_{r-1}$, set $A=\sum_\ell b_{\ell+1}c_\ell L_{\ell,s}$. Under the assumptions of Theorem~\ref{concentrationhiersarchy},
\be\label{firstBL}
\operatorname{Var}(A\mid\sigma=\tau)
\leq\frac4{N^2}\sum_{\ell=0}^{r-1}b_{\ell+1}c_\ell^2
\E[\theta_\ell^{\mathsf T}H_\ell\theta_\ell\mid\sigma=\tau],
\qquad \theta_\ell=P_s(\tau-M_\ell).
\ee
Moreover,
\be\label{eq:BL-total-variance}
\operatorname{Var}(A)
\leq\frac4{N^2}\sum_{\ell=0}^{r-1}b_{\ell+1}c_\ell^2
\E\operatorname{tr}(H_{\ell,ss}C_{\ell,ss}).
\ee
\end{lemma}
\begin{proof}
Fix $\sigma=\tau$. Set $B_\ell:=\nabla_\Gamma^2\widehat F_\ell \succeq0$ and let $Jv=(0,v,\ldots,v)$, where the first component is in $\R^d$ and there are $r$ copies of $v\in\R^N$. Since $\widehat F_\ell=F_\ell(y_\ell;g)+\chi(g_0)$,
\[
J^{\mathsf T}\nabla_\Gamma \widehat F_\ell=\nabla_yF_\ell,
\qquad J^{\mathsf T}B_\ell J=H_\ell,
\qquad D_\Gamma(\nabla_yF_\ell)=J^{\mathsf T}B_\ell.
\]
Here the last two identities are evaluated at $\mathscr Y$ when random quantities appear. With $v_\ell=J\theta_\ell$,
\be\label{eq:BL-observable-gradient}
\nabla_\Gamma A=\frac2N\sum_\ell b_{\ell+1}c_\ell B_\ell v_\ell.
\ee
Convexity and \eqref{eq:potential-convex-decomposition} imply
\be\label{eq:BL-Hessian-domination}
Q_\tau:=\nabla_\Gamma^2\Phi_\tau
\succeq\sum_\ell b_{\ell+1}B_\ell.
\ee
For $\varepsilon>0$, use the conditional probability density proportional to $e^{-\Phi_\tau-\varepsilon|\Gamma|^2/2}$, whose potential has Hessian $Q_{\tau,\varepsilon}=Q_\tau+\varepsilon I$. For $w=\sum_\ell b_{\ell+1}c_\ell B_\ell v_\ell$, completing squares gives
\begin{align}\label{eq:BL-matrix-estimate}
w^{\mathsf T}Q_{\tau,\varepsilon}^{-1}w
&=\sup_x\{2w\cdot x-x^{\mathsf T}Q_{\tau,\varepsilon}x\}
\nonumber\\
&\leq\sup_x\sum_\ell b_{\ell+1}
\left(2c_\ell v_\ell^{\mathsf T}B_\ell x-x^{\mathsf T}B_\ell x\right)
\leq\sum_\ell b_{\ell+1}c_\ell^2v_\ell^{\mathsf T}B_\ell v_\ell.
\end{align}
The Brascamp--Lieb inequality $\operatorname{Var}(A)\leq\E[\nabla A^{\mathsf T} Q_{\tau,\varepsilon}^{-1}\nabla A]$ and \eqref{eq:BL-observable-gradient} imply \eqref{firstBL} for this regularized law. Pass to $\varepsilon\downarrow0$ by dominated convergence: $A$ is bounded, and $0\leq\theta_\ell^{\mathsf T}H_\ell\theta_\ell\leq4N^2$. This proves \eqref{firstBL} without a strict-convexity assumption. Averaging over $\sigma$ gives
\[
\E[\theta_\ell^{\mathsf T}H_\ell\theta_\ell]
=\E\operatorname{tr}(H_{\ell,ss}C_{\ell,ss}).
\]
Finally, \eqref{eq:transitivegroup} makes $\E[A\mid\sigma]$ constant, so total variance proves \eqref{eq:BL-total-variance}.
\end{proof}

We are ready to complete the proof of Theorem~\ref{concentrationhiersarchy}. Since $\mathcal W_{N,r}\leq1$, the stated estimate is immediate if $k\delta>1/2$. Suppose $k\delta\leq1/2$. By \eqref{eq:discrete-V-bound},
\[
\mathcal W_{N,r}\leq T_1+T_2,
\quad
T_1:=\frac1{N^2}\sum_{\ell,s}b_{\ell+1}
\E\operatorname{tr}(C_{\ell,ss}^2),
\quad
T_2:=\sum_{\ell,s}b_{\ell+1}\operatorname{Var}(L_{\ell,s}).
\]
For $i=1,\ldots,k$, let
\[
\Delta_i:=\{\ell:(i-1)/k\leq a_\ell<i/k\},
\qquad \beta_i:=\sum_{\ell\in\Delta_i}b_{\ell+1}.
\]
The mesh bound gives $1/k-\delta\leq\beta_i\leq1/k+\delta$, hence $1/(2k)\leq\beta_i\leq2/k$. Outside the first block, $a_{\ell+1}\geq1/k$, so $C_{\ell,ss}\preceq2kH_{\ell,ss}$. At every level,
\[
\sum_s\operatorname{tr}(C_{\ell,ss}^2)\leq N^2,
\qquad\sum_s\operatorname{tr}(H_{\ell,ss}^2)
\leq\operatorname{tr}(H_\ell^2).
\]
The trace estimate yields
\[
T_1\leq\frac2k+\frac{4k^2}{N^2}
\sum_\ell b_{\ell+1}\E\operatorname{tr}(H_\ell^2)
\leq\frac2k+\frac{4k^2}{\kappa N}+8k^2\delta.
\]
For $T_2$, the bound $-3\lambda_{s,N}\leq L_{\ell,s}\leq\lambda_{s,N}$ gives $\sum_s\operatorname{Var}(L_{\ell,s})\leq4$. The first block contributes at most $8/k$. For $i\geq2$, put
\[
\overline L_{i,s}:=\frac1{\beta_i}
\sum_{\ell\in\Delta_i}b_{\ell+1}L_{\ell,s}.
\]
The exact weighted variance identity is
\begin{align*}
\frac1{\beta_i}\sum_{\ell\in\Delta_i}b_{\ell+1}
\operatorname{Var}(L_{\ell,s})
&=\operatorname{Var}(\overline L_{i,s})\\
&\quad+\frac1{2\beta_i^2}
\sum_{\ell,\ell'\in\Delta_i}b_{\ell+1}b_{\ell'+1}
\operatorname{Var}(L_{\ell,s}-L_{\ell',s}).
\end{align*}
Since $G_\ell$ is nondecreasing in $[0,1]$, \eqref{eq:discrete-gain-increments} bounds the total within-block contribution by
\[
8\sum_{i=2}^k\beta_i
(G_{\max\Delta_i}-G_{\min\Delta_i})\leq\frac{16}{k}.
\]
Apply \eqref{eq:BL-total-variance} with $c_\ell=\beta_i^{-1}\mathds{1}_{\Delta_i}(\ell)$. After multiplication by $\beta_i$ and summation,
\begin{align*}
\sum_{i=2}^k\beta_i\sum_s\operatorname{Var}(\overline L_{i,s})
&\leq\frac{8k}{N^2}
\sum_{\ell\notin\Delta_1,s}b_{\ell+1}
\E\operatorname{tr}(H_{\ell,ss}C_{\ell,ss})\\
&\leq\frac{16k^2}{N^2}
\sum_\ell b_{\ell+1}\E\operatorname{tr}(H_\ell^2)
\leq\frac{16k^2}{\kappa N}+32k^2\delta.
\end{align*}
Thus
\[
T_2\leq\frac{24}{k}+\frac{16k^2}{\kappa N}+32k^2\delta.
\]
Adding the estimates proves the first assertion. If $\kappa N\geq1$, choose
\[
k=\left\lfloor\min\{(\kappa N)^{1/3},\delta^{-1/3}\}\right\rfloor.
\]
This is an integer between $1$ and $r$, since $\delta\geq1/r$. If $\kappa N<1$, use $\mathcal W_{N,r}\leq\sum_s\lambda_{s,N}^2\leq1$. This proves the stated rate.
\end{proof}

\section{Endpoint interpolation in mean-field models}
\label{sec:ni-endpoint}

We first recover the Cramér--Varadhan formula for deterministic mean-field models by interpolation. For deterministic $p$-spin ferromagnets, the connection between
interpolation and nonlinear evolution equations was previously studied
in \cite{FachechiBurgers21}, where the interpolated magnetization
is related to the Burgers hierarchy.

In deterministic models convexity of the pressure in the interpolation parameter gives a lower bound from the tangent at the decoupled endpoint and an upper bound from the tangent at the interacting endpoint. Concentration lets us express the endpoint derivatives in terms of the mean order parameter, up to a vanishing error. At the decoupled endpoint this follows from the product structure. At the interacting endpoint we obtain concentration by adding a vanishing field.

We then follow the same argument on the Nishimori line, where convexity along the interpolation comes from joint convexity in the Gaussian channel strengths.

\subsection{Deterministic mean-field models and Varadhan's formula}

Consider a multispecies system with $N_s=|I_s|$ and $\lambda_{s,N}:=N_s/N\to\lambda_s>0$. Let $\mu_s$ be probability measures supported on $[-K,K]$, where $0<K<\infty$, and set $\mu_N:=\bigotimes_{s=1}^S\mu_s^{\otimes N_s}$. For $U\in C^2([-K,K]^S)$, define
\[
m_{N,s}(\sigma):=\frac1N\sum_{i\in I_s}\sigma_i,
\qquad
P_N^U(h):=\frac1N\log\int
e^{N[U(m_N(\sigma))+h\cdot m_N(\sigma)]}\,\mu_N(d\sigma).
\]
Write the scalar log moment-generating functions and their conjugates as
\[
\Lambda_s^{\mathrm D}(b):=\log\int e^{bx}\,\mu_s(dx),
\qquad
(\Lambda_s^{\mathrm D})^*(q)
:=\sup_{b\in\R}\{bq-\Lambda_s^{\mathrm D}(b)\}.
\]
Applying Cramér's theorem to the species means and then Varadhan's lemma gives the formula
\be\label{eq:det-endpoint-formula}
\lim_{N\to\infty}P_N^U(0)
=
\sup_{m\in\prod_s[-K\lambda_s,K\lambda_s]}
\left\{
U(m)-\sum_s\lambda_s
(\Lambda_s^{\mathrm D})^*
\left(\frac{m_s}{\lambda_s}\right)
\right\}.
\ee
We derive \eqref{eq:det-endpoint-formula} from the endpoint tangents.

\paragraph{Interpolation and convexity.}
For $b,h\in\R^S$, use the affine interpolation
\[
\varphi_N(t):=\frac1N\log\int
e^{N[(1-t)b\cdot m_N+t(U(m_N)+h\cdot m_N)]}\,\mu_N(d\sigma),
\qquad 0\leq t\leq1.
\]
Write $\langle\cdot\rangle_t$ for the corresponding Gibbs expectation. The endpoint pressures are $\varphi_N(0)=\sum_s\lambda_{s,N}\Lambda_s^{\mathrm D}(b_s)$ and $\varphi_N(1)=P_N^U(h)$. Differentiation gives
\[
\varphi_N'(t)=\langle U(m_N)+(h-b)\cdot m_N\rangle_t,
\qquad
\varphi_N''(t)=N\operatorname{Var}_t\big(U(m_N)+(h-b)\cdot m_N\big)\geq0.
\]
Thus
\be\label{eq:det-endpoint-tangents}
\varphi_N(0)+\varphi_N'(0)
\leq \varphi_N(1)
\leq \varphi_N(0)+\varphi_N'(1).
\ee
At either endpoint, Taylor's formula gives
\be\label{eq:det-endpoint-taylor}
\left|\langle U(m_N)\rangle_t-U(\langle m_N\rangle_t)\right|
\leq \frac{C_U}{2}\sum_s\operatorname{Var}_t(m_{N,s}),
\qquad
C_U:=\sup_{x\in[-K,K]^S}\|\nabla^2 U(x)\|_{\mathrm{op}} .
\ee

\paragraph{Lower bound.}
Take $h=0$. At $t=0$ the spins are independent under the scalar exponential tilts. With $q_s(b_s):=(\Lambda_s^{\mathrm D})'(b_s)$ and $m_{N,s}^0(b):=\lambda_{s,N}q_s(b_s)$, we have
\[
\langle m_{N,s}\rangle_0=m_{N,s}^0(b),
\qquad
\operatorname{Var}_0(m_{N,s})\leq\frac{K^2N_s}{N^2}.
\]
The tangent at $t=0$ and \eqref{eq:det-endpoint-taylor} therefore give
\[
P_N^U(0)\geq
U(m_N^0(b))-\sum_s\lambda_{s,N}
(\Lambda_s^{\mathrm D})^*(q_s(b_s))-\frac{C_UK^2}{2N},
\]
where convex duality identifies $b_sq_s(b_s)-\Lambda_s^{\mathrm D}(b_s)$ with $(\Lambda_s^{\mathrm D})^*(q_s(b_s))$. Let $N\to\infty$ at fixed $b$, and then optimize over $b$. For a nonconstant prior the tilted means run through the interior of the convex hull of its support. Finite-cost boundary means follow by approximation, using convexity and lower semicontinuity of the conjugate. For a constant prior the unique finite-cost mean is attained by every tilt. This gives the lower bound in \eqref{eq:det-endpoint-formula}.

\paragraph{Upper bound.}
We first choose a small field that makes the magnetizations concentrate at $t=1$. Take $s_N\downarrow0$ with $Ns_N^2\to\infty$. For $e=(1,\ldots,1)$, let $x_N$ maximize
\[
x\longmapsto P_N^U(s_Nx)-\frac12|x-e|^2
\]
on $\R^S$, and set $h_N:=s_Nx_N$. Boundedness of $m_N$ gives a uniform Lipschitz bound for $P_N^U$, so a maximizer exists. Since the gradient of $P_N^U$ is the mean magnetization and its Hessian is $N$ times the covariance, the first and second derivative conditions give
\[
|x_N-e|\leq Ks_N,
\qquad
\operatorname{Cov}_{h_N}(m_N)
\preceq\frac1{Ns_N^2}I_S,
\]
where the covariance is taken in the interacting Gibbs measure at field $h_N$. Thus $h_N\to0$, its effect on the pressure vanishes, and the magnetizations concentrate at this endpoint.

Use the tangent at $t=1$ with $h=h_N$. Write $\widetilde m_N$ for the interacting mean magnetization at field $h_N$. By \eqref{eq:det-endpoint-taylor} and the Lipschitz bound for the pressure,
\[
P_N^U(0)\leq
U(\widetilde m_N)+\sum_s\lambda_{s,N}\Lambda_s^{\mathrm D}(b_s)
-b\cdot\widetilde m_N+e_N,
\qquad
e_N:=2K|h_N|+\frac{C_US}{2Ns_N^2}\longrightarrow0.
\]
The interacting endpoint was chosen before $b$, so both $\widetilde m_N$ and $e_N$ are independent of $b$. Taking the infimum over $b$ turns the scalar terms into $-\sum_s\lambda_{s,N}(\Lambda_s^{\mathrm D})^* (\widetilde m_{N,s}/\lambda_{s,N})$. Set $q_{N,s}:=\widetilde m_{N,s}/\lambda_{s,N}$ and $c_N:=\min_s(\lambda_{s,N}/\lambda_s)$. By continuity of $U$ on the compact cube and $c_N\to1$, we have $U((\lambda_{s,N}q_s)_s)=c_NU((\lambda_s q_s)_s)+o(1)$ uniformly for $q\in[-K,K]^S$. Since the conjugates are nonnegative and $\lambda_{s,N}\geq c_N\lambda_s$, evaluating the preceding bound at $q_N$ and taking the supremum over $q$ gives
\[
P_N^U(0)\leq c_N\sup_{q\in[-K,K]^S}\left\{U((\lambda_s q_s)_s)-\sum_s\lambda_s(\Lambda_s^{\mathrm D})^*(q_s)\right\}+e_N+o(1).
\]
Letting $N\to\infty$ and writing $m_s=\lambda_sq_s$ gives the upper bound in \eqref{eq:det-endpoint-formula}.

The interaction $U$ may be nonconvex. Convexity of the interpolating pressure gives the two tangent inequalities, and concentration controls the Taylor remainder. 

\subsection{Mean-field models on the Nishimori line}

We now apply the same argument to Bayes-optimal inference in Gaussian channels. The problem is to reconstruct a signal from noisy observations. The posterior distribution is a Gibbs measure with noncentered Gaussian interactions. The overlap with the signal now plays the role of the magnetization, and the scalar Gaussian channels play the role of the exponential tilts.

\paragraph{Model and scalar channels.}
Keep the species and priors of the preceding subsection, and write
\[
\nu_s:=\int x\,\mu_s(dx),
\qquad
\rho_s:=\int x^2\,\mu_s(dx).
\]
We keep the notation $R_s(\sigma,\tau):=N^{-1}\sum_{i\in I_s}\sigma_i\tau_i$. Let $X_N$ be centered Gaussian with covariance $\E X_N(\sigma)X_N(\tau)=N\xi(R(\sigma,\tau))$, where $\xi$ has the nonnegative-coefficient expansion \eqref{eq:covaseries}. For bounded spins of size $K$, we assume this expansion is absolutely convergent on $[-K^2,K^2]^S$. We first work with finite polynomials. The final truncation argument covers the infinite series.

Write $X_N(\sigma)=\sum_b g_bv_b(\sigma)$, where the $g_b$ are independent standard Gaussian and $\sum_bv_b(\sigma)v_b(\tau)=N\xi(R(\sigma,\tau))$. For a signal $\sigma^*\sim\mu_N$, independent of the Gaussian noises, the observations are
\be\label{ee:observ}
O_b=\sqrt t\,v_b(\sigma^*)+g_b,
\qquad
o_i=\sqrt{h_s}\,\sigma_i^*+z_i,
\quad i\in I_s,
\ee
where $t\geq0$, $h\in\R_+^S$, and the $z_i$ are independent standard Gaussians. Expanding the Gaussian likelihood shows that the posterior is the Gibbs measure induced by the Hamiltonian $H_{N,t,h}^{\mathrm{Bayes}}$ with a priori measure $\mu_N$, where
\begin{align}
H_{N,t,h}^{\mathrm{Bayes}}(\sigma)
&:=\sqrt t\,X_N(\sigma)
+tN\xi(R(\sigma,\sigma^*))
-\frac{tN}{2}\xi(R(\sigma,\sigma))\nonumber\\
&\quad+\sum_s\sum_{i\in I_s}
\left(\sqrt{h_s}\,z_i\sigma_i+h_s\sigma_i^*\sigma_i
-\frac{h_s}{2}\sigma_i^2\right),
\label{eq:ni-H}\\
P_N^{\mathrm{Bayes}}(t,h)
&:=\frac1N\E\log\int
e^{H_{N,t,h}^{\mathrm{Bayes}}(\sigma)}\,\mu_N(d\sigma).
\label{eq:ni-pressure}
\end{align}
Here $\E$ averages over the signal and all noises, and $\langle\cdot\rangle_{t,h}$ denotes posterior replica expectation.

For $b\geq0$, define the scalar pressure and its half-scaled conjugate
\begin{align}
\Lambda_s(b)
&:=\E\log\int
\exp\left(\sqrt b\,zx+b x^*x-\frac b2x^2\right)\mu_s(dx),
\qquad x^*\sim\mu_s,\quad z\sim\mathcal N(0,1),\nonumber\\
\Lambda_s^*(q)
&:=\sup_{b\geq0}\left\{\frac{bq}{2}-\Lambda_s(b)\right\}.
\label{eq:ni-scalar}
\end{align}
The scalar signal and noise are independent. At $t=0$ the posterior factorizes over sites, and therefore
\be\label{eq:ni-decoupled}
P_N^{\mathrm{Bayes}}(0,h)
=\sum_s\lambda_{s,N}\Lambda_s(h_s).
\ee

\begin{proposition}[Endpoint variational formula]\label{prop:ni-formula}
Under the assumptions above, let $\mathcal D_\lambda:=\prod_s[0,\lambda_s\rho_s]$. Then
\be\label{eq:ni-formula}
\lim_{N\to\infty}P_N^{\mathrm{Bayes}}(1,0)
=\sup_{m\in\mathcal D_\lambda}
\left\{\frac12\xi(m)
-\sum_s\lambda_s\Lambda_s^*\left(\frac{m_s}{\lambda_s}\right)\right\}.
\ee
The functional equals $-\infty$ when a conjugate is infinite. For any fixed $t\geq0$, the same formula holds with $P_N^{\mathrm{Bayes}}(t,0)$ on the left and $t\xi(m)/2$ on the right.
\end{proposition}

To use the endpoint tangents, we first establish joint convexity in the channel strengths and then show that a small Gaussian channel makes the overlap concentrate at the interacting endpoint. The Gaussian-channel identities and perturbation mechanism are standard \cite{PP09,BarbierMacris19}. Throughout these auxiliary arguments, $\xi$ is a finite polynomial.

\paragraph{Nishimori identity and joint convexity.}
Conditionally on the observations, the signal and independently sampled posterior replicas are independent with the same law. Consequently, for every bounded measurable $f$,
\be\label{eq:ni-identity}
\E\langle f(\sigma^1,\ldots,\sigma^k,\sigma^*)\rangle
=\E\langle f(\sigma^1,\ldots,\sigma^k,\sigma^{k+1})\rangle.
\ee

The following lemma extends the squared-covariance identity of Morita, Nishimori and Contucci~\cite[Eqs.~(7)--(8)]{ContucciMoritaNishimori} from Ising spin products on the Nishimori line to arbitrary bounded observables in Gaussian channels. The joint convexity also follows from the mutual-information Hessian formula of Payaró and Palomar~\cite[Eq.~(69)]{PP09}.

\begin{lemma}[Joint convexity of Gaussian channels]\label{lem:ni-channel-convexity}
Let $\mu$ be a probability measure and $v_1,\ldots,v_D$ bounded measurable functions. For $\sigma^*\sim\mu$ and independent standard Gaussians $Z_b$, define
\[
\mathcal H_\theta(\sigma)
:=\sum_{b=1}^D\left(
\sqrt{\theta_b}\,Z_bv_b(\sigma)
+\theta_bv_b(\sigma^*)v_b(\sigma)
-\frac{\theta_b}{2}v_b(\sigma)^2\right),
\qquad
\mathcal F(\theta):=\E\log\int e^{\mathcal H_\theta}\,d\mu.
\]
Then $\mathcal F$ is jointly convex on $\R_+^D$.
\end{lemma}

\begin{proof}
For strictly positive strengths, write $u_b:=\langle v_b\rangle_\theta$ and $C_{bc}:=\langle v_bv_c\rangle_\theta-u_bu_c$. Gaussian integration by parts and the Nishimori identity imply
\be\label{eq:ni-hessian}
\partial_{\theta_b}\mathcal F=\frac12\E u_b^2,
\qquad
\partial_{\theta_c}\partial_{\theta_b}\mathcal F
=\frac12\E C_{bc}^2.
\ee
To verify the second identity, add an independent observation $W=\sqrt\delta\,v_c(\sigma^*)+Z'$. Combining it with the original observation of $v_c$ increases that channel strength by $\delta$. If $u_b^{(\delta)}$ is the new posterior mean, the tower property gives $\E[u_b^{(\delta)}\mid\text{original observations}]=u_b$, hence
\[
\E\big(u_b^{(\delta)}\big)^2-\E u_b^2
=\E\big(u_b^{(\delta)}-u_b\big)^2.
\]
Expansion of the additional likelihood yields $u_b^{(\delta)}-u_b=\sqrt\delta\,Z'C_{bc}+O_{L^2}(\delta)$. Dividing the preceding identity by $\delta$ gives the second derivative in \eqref{eq:ni-hessian}. Boundedness justifies differentiation and the likelihood expansion. Finally, for every $a\in\R^D$,
\[
\sum_{b,c}a_ba_c\E C_{bc}^2
=\E\left\langle
\left(\sum_ba_b[v_b(\sigma^1)-u_b]
                    [v_b(\sigma^2)-u_b]\right)^2
\right\rangle\geq0.
\]
Thus the Hessian is positive semidefinite. Continuity extends convexity to zero strengths; the first derivative formulas extend there as one-sided derivatives.
\end{proof}

Applying the lemma to the interaction features and the single-site channels proves joint convexity of $(t,h)\mapsto P_N^{\mathrm{Bayes}}(t,h)$, with
\begin{align}
\partial_tP_N^{\mathrm{Bayes}}(t,h)
&=\frac12\E\langle\xi(R(\sigma,\sigma^*))\rangle_{t,h},
\nonumber\\
\partial_{h_s}P_N^{\mathrm{Bayes}}(t,h)
&=\frac12\E\langle R_s(\sigma,\sigma^*)\rangle_{t,h}
=\frac1{2N}\sum_{i\in I_s}\E\langle\sigma_i\rangle_{t,h}^2.
\label{eq:ni-derivatives}
\end{align}
Conditional Jensen's inequality, followed by Nishimori, gives
\be\label{eq:ni-mean-bounds}
0\leq\E\langle R_s(\sigma,\sigma^*)\rangle_{t,h}
\leq\lambda_{s,N}\rho_s,
\qquad
0\leq P_N^{\mathrm{Bayes}}(t,h)-P_N^{\mathrm{Bayes}}(t,0)
\leq\frac12\sum_s\lambda_{s,N}\rho_sh_s.
\ee

\begin{lemma}[Concentration at one endpoint]\label{lem:ni-endpoint-concentration}
Fix the interaction strength $t=1$, and write
\[
m_{N,s}(h):=\E\langle R_s(\sigma,\sigma^*)\rangle_{1,h},
\qquad
V_{N,s}(h):=\E\left\langle
\big(R_s(\sigma,\sigma^*)-m_{N,s}(h)\big)^2\right\rangle_{1,h}.
\]
There is a deterministic sequence $\varepsilon_N\to0$, independent of the realized signal and noises, such that
\be\label{eq:ni-perturbation}
\sum_sV_{N,s}(\varepsilon_N)\longrightarrow0,
\qquad
P_N^{\mathrm{Bayes}}(1,\varepsilon_N)
-P_N^{\mathrm{Bayes}}(1,0)\longrightarrow0.
\ee
\end{lemma}

\begin{proof}
We control thermal and disorder fluctuations separately. Constants $C$ may depend on the fixed model and priors, but not on $N$. Let $F_N(h):=N^{-1}\log\int e^{H_{N,1,h}^{\mathrm{Bayes}}}\,d\mu_N$. Uniformly for $h\in[0,2]^S$,
\be\label{eq:ni-pressure-concentration}
\operatorname{Var}(F_N(h))\leq C/N.
\ee
Indeed, conditionally on $\sigma^*$, its squared Gaussian gradient is at most $C/N$: boundedness of the spins gives $\sum_b\langle v_b\rangle^2 \leq\langle\sum_bv_b^2\rangle\leq CN$. Gaussian Poincaré controls the conditional variance. Replacing one planted coordinate changes each overlap by $O(N^{-1})$ and the planted Hamiltonian by at most $C$. Thus $\E[F_N\mid\sigma^*]$ changes by at most $C/N$, and Efron--Stein controls its variance. Total variance proves \eqref{eq:ni-pressure-concentration}.

For $h_s>0$, define the score
\[
\mathscr L_s(\sigma)
:=\frac1N\partial_{h_s}H_{N,1,h}^{\mathrm{Bayes}}(\sigma)
=\frac1N\sum_{i\in I_s}
\left(\sigma_i^*\sigma_i+\frac{z_i\sigma_i}{2\sqrt{h_s}}
-\frac12\sigma_i^2\right).
\]
Then $\partial_{h_s}F_N=\langle\mathscr L_s\rangle$ and $\E\langle\mathscr L_s\rangle=m_{N,s}/2$. Write $R_s=R_s(\sigma,\sigma^*)$, $A:=\E\langle R_s^2\rangle$ and $B:=\E\langle R_s\rangle^2$. Gaussian integration by parts and \eqref{eq:ni-identity} give $\E\langle\mathscr L_sR_s\rangle=A-B/2$. Their covariance under the full measure is consequently $(V_{N,s}+A-B)/2\geq V_{N,s}/2$. Cauchy--Schwarz and total variance therefore yield
\be\label{eq:ni-score-control}
V_{N,s}(h)\leq4\left\{
\E\langle(\mathscr L_s-\langle\mathscr L_s\rangle)^2\rangle
+\operatorname{Var}(\partial_{h_s}F_N)\right\}.
\ee

Fix the other coordinates, set $u=h_s$, and write $f(u)=F_N(h)$, $p(u)=\E f(u)$. For $0<w\leq\eta\leq1/2$, average over $u\in[\eta,\eta+w]$. Differentiation and Gaussian integration by parts give
\[
p''(u)=N\E\langle
(\mathscr L_s-\langle\mathscr L_s\rangle)^2\rangle
-\frac1{4Nu}\sum_{i\in I_s}\E
\big(\langle\sigma_i^2\rangle-\langle\sigma_i\rangle^2\big).
\]
The bounds $0\leq p'\leq\lambda_{s,N}\rho_s/2$ imply
\[
\frac1w\int_\eta^{\eta+w}
\E\langle(\mathscr L_s-\langle\mathscr L_s\rangle)^2\rangle\,du
\leq C\left(\frac1{Nw}+\frac1{N\eta}\right).
\]

To control the disorder term, let $A_{N,s}:=KN^{-1}\sum_{i\in I_s}|z_i|$ and $G(u):=f(u)-A_{N,s}\sqrt u$. Direct differentiation gives $f''(u)\geq-A_{N,s}/(4u^{3/2})$, so $G$ is convex. Moreover $\operatorname{Var}(G(u))+\operatorname{Var}(A_{N,s})\leq C/N$ for $u\in[0,2]$. Put $\overline G:=\E G$. For $0<\delta\leq\eta/2$, the convexity secant inequalities imply
\begin{align*}
|G'(u)-\overline G'(u)|
&\leq\frac1\delta\sum_{v\in\{u-\delta,u,u+\delta\}}
|G(v)-\overline G(v)|+B(u),\\
B(u)&:=\overline G'(u+\delta)-\overline G'(u-\delta)\geq0.
\end{align*}
Since $\overline G'(v)=p'(v)-\E A_{N,s}/(2\sqrt v)$, its absolute value is at most $C/\sqrt\eta$ for $v\in[\eta-\delta,\eta+w+\delta]$. Monotonicity then gives
\[
0\leq B(u)\leq\frac C{\sqrt\eta},
\qquad
\int_\eta^{\eta+w}B(u)\,du\leq\frac{C\delta}{\sqrt\eta},
\qquad
\int_\eta^{\eta+w}B(u)^2\,du\leq\frac{C\delta}{\eta}.
\]
Squaring the secant estimate and using $f'=G'+A_{N,s}/(2\sqrt u)$ gives
\[
\frac1w\int_\eta^{\eta+w}\operatorname{Var}(f'(u))\,du
\leq C\left(\frac1{N\delta^2}+\frac{\delta}{w\eta}
+\frac1{N\eta}\right).
\]
All estimates are uniform in the remaining coordinates in $[\eta,\eta+w]$. Integrating them and using \eqref{eq:ni-score-control} proves
\be\label{eq:ni-window}
\frac1{w^S}\int_{[\eta,\eta+w]^S}\sum_sV_{N,s}(h)\,dh
\leq C\left(\frac1{Nw}+\frac1{N\eta}
+\frac1{N\delta^2}+\frac{\delta}{w\eta}\right).
\ee
Take $\eta=N^{-1/16}$, $w=\eta^2$ and $\delta=\eta N^{-1/3}$, for sufficiently large $N$. The right-hand side is at most $CN^{-5/24}$. Choose a deterministic point $\varepsilon_N$ of the box at which $\sum_sV_{N,s}$ is at most twice its average. Then $|\varepsilon_N|\leq CN^{-1/16}$ and the first assertion of \eqref{eq:ni-perturbation} follows. The pressure assertion follows from \eqref{eq:ni-mean-bounds}.
\end{proof}

\begin{proof}[Proof of Proposition~\ref{prop:ni-formula}]
We first assume that $\xi$ is a finite polynomial. We interpolate affinely in the channel strengths and take the two endpoint tangents as in \eqref{eq:det-endpoint-tangents}. For $b,\varepsilon\in\R_+^S$, set
\[
\varphi_N(a):=P_N^{\mathrm{Bayes}}
\big(a,(1-a)b+a\varepsilon\big),\qquad 0\leq a\leq1.
\]
Joint convexity and \eqref{eq:ni-derivatives} give
\begin{align}
\varphi_N(0)+\varphi_N'(0)
&\leq\varphi_N(1)
\leq\varphi_N(0)+\varphi_N'(1),
\label{eq:ni-tangents}\\
\varphi_N'(a)
&=\frac12\E\langle\xi(R(\sigma,\sigma^*))\rangle_a
+\frac12\sum_s(\varepsilon_s-b_s)
\E\langle R_s(\sigma,\sigma^*)\rangle_a.
\nonumber
\end{align}
Endpoint derivatives are understood one-sided. For $C_\xi:=\sup_{x\in[-K^2,K^2]^S}\|\nabla^2\xi(x)\|_{\mathrm{op}}$, Taylor's formula gives
\be\label{eq:ni-taylor}
\left|\E\langle\xi(R)\rangle
-\xi(\E\langle R\rangle)\right|
\leq\frac{C_\xi}{2}\sum_s
\E\langle(R_s-\E\langle R_s\rangle)^2\rangle.
\ee

\emph{Lower bound.}
Take $\varepsilon=0$, so $\varphi_N(1)=P_N^{\mathrm{Bayes}}(1,0)$. Write $q_s(b):=2\Lambda_s'(b)$ and $m_{N,s}^0(b):=\lambda_{s,N}q_s(b_s)$. At $a=0$, posterior replicas and the signal form independent scalar-channel triples across sites. Thus
\[
\E\langle R_s\rangle_0=m_{N,s}^0(b),
\qquad
\E\langle(R_s-m_{N,s}^0(b))^2\rangle_0
\leq\frac{K^4N_s}{N^2}.
\]
The first tangent inequality and \eqref{eq:ni-taylor} imply
\be\label{eq:ni-lower}
P_N^{\mathrm{Bayes}}(1,0)
\geq\frac12\xi(m_N^0(b))
+\sum_s\lambda_{s,N}
\left(\Lambda_s(b_s)-\frac{b_sq_s(b_s)}2\right)-\frac CN.
\ee
The scalar-channel identities are
\[
q_s(b)=\E\langle x\rangle_b^2,
\qquad
\Lambda_s''(b)=\frac12\E
\big(\langle x^2\rangle_b-\langle x\rangle_b^2\big)^2\geq0.
\]
In particular, $q_s$ is continuous and nondecreasing, $q_s(0)=\nu_s^2$, and $q_s(b)\to\rho_s$ as $b\to\infty$. For the last limit, the scalar posterior mean minimizes squared error, and comparison with the estimator $(\sqrt b\,x^*+z)/\sqrt b$ gives $\rho_s-q_s(b)\leq1/b$. Convex duality therefore yields
\[
\Lambda_s(b)-\frac{bq_s(b)}2=-\Lambda_s^*(q_s(b)).
\]
For a nonconstant prior, the range of $q_s$ contains $[\nu_s^2,\rho_s)$; every finite-cost endpoint $\rho_s$ is recovered by approximation, using convexity and lower semicontinuity of $\Lambda_s^*$. For a constant prior $q_s(b)=\rho_s=\nu_s^2$ for all $b$, so no endpoint approximation is needed. Finally, $\Lambda_s(b)\geq b\nu_s^2/2$ implies $\Lambda_s^*(q)=0$ for $0\leq q\leq\nu_s^2$. Replacing such a $q$ by $\nu_s^2$ leaves its cost unchanged and cannot decrease $\xi$, which is coordinatewise nondecreasing on the positive orthant. These observations show that optimization over the scalar-channel range recovers the full supremum in \eqref{eq:ni-formula}. Taking $N\to\infty$ in \eqref{eq:ni-lower} and then optimizing over $b$ proves the lower bound.

\emph{Upper bound.}
Choose $\varepsilon=\varepsilon_N$ from Lemma~\ref{lem:ni-endpoint-concentration}, before choosing $b$, and let $\widetilde m_{N,s}:=m_{N,s}(\varepsilon_N)$. The second tangent inequality gives
\begin{align*}
P_N^{\mathrm{Bayes}}(1,0)
&\leq P_N^{\mathrm{Bayes}}(1,\varepsilon_N)\\
&\leq\frac12\xi(\widetilde m_N)
+\sum_s\lambda_{s,N}\Lambda_s(b_s)
-\frac12 b\cdot\widetilde m_N+e_N,
\end{align*}
where we may take the nonnegative error
\[
e_N:=\frac{C_\xi}{4}\sum_sV_{N,s}(\varepsilon_N)
+\frac12\sum_s\lambda_{s,N}\rho_s\varepsilon_{N,s}
\longrightarrow0.
\]
As in the deterministic argument, both $\widetilde m_N$ and $e_N$ depend only on the interacting endpoint. We may therefore take the infimum over $b\in\R_+^S$ to obtain
\be\label{eq:ni-upper}
P_N^{\mathrm{Bayes}}(1,0)
\leq\frac12\xi(\widetilde m_N)
-\sum_s\lambda_{s,N}
\Lambda_s^*\left(\frac{\widetilde m_{N,s}}{\lambda_{s,N}}\right)+e_N.
\ee
To pass to the limit, use the fixed compact domain $q_{N,s}:=\widetilde m_{N,s}/\lambda_{s,N}\in[0,\rho_s]$. Along a subsequence realizing the upper limit, take a further subsequence such that $q_N\to q$. Since each $\Lambda_s^*$ is nonnegative and lower semicontinuous,
\[
\liminf_N\sum_s\lambda_{s,N}\Lambda_s^*(q_{N,s})
\geq\sum_s\lambda_s\Lambda_s^*(q_s).
\]
Continuity of $\xi$ and $\lambda_{s,N}\to\lambda_s$ now show that the upper limit of \eqref{eq:ni-upper} is at most the functional in \eqref{eq:ni-formula} evaluated at $m_s=\lambda_sq_s$. This proves the upper bound for finite polynomials.

\emph{Extension to an infinite covariance series.}
Let $\xi^{(L)}$ retain the terms of degree at most $L$, and put
\[
d_L:=\sum_{p>L}\sum_{s_1,\ldots,s_p\leq S}
\beta_{s_1,\ldots,s_p}^2K^{2p}\longrightarrow0.
\]
Turn on the omitted Gaussian channels with a common strength $a\in[0,1]$. The first identity in \eqref{eq:ni-hessian} and conditional Jensen imply, uniformly in $N$,
\[
0\leq P_N^{\mathrm{Bayes},\xi}(1,0)
-P_N^{\mathrm{Bayes},\xi^{(L)}}(1,0)
\leq\frac1{2N}\E\sum_{b\text{ omitted}}v_b(\sigma^*)^2
\leq\frac{d_L}{2}.
\]
For infinitely many omitted channels this estimate follows first between finite truncations and then by passage to the limit. Equivalently, the countable-channel model is defined by this limit. The variational suprema for $\xi$ and $\xi^{(L)}$ differ by at most $d_L/2$, since the scalar conjugates are unchanged and $\sup_{m\in\mathcal D_\lambda}|\xi(m)-\xi^{(L)}(m)|\leq d_L$. Apply the polynomial result at fixed $L$, let $N\to\infty$, and then let $L\to\infty$. This proves \eqref{eq:ni-formula} for the full series. Replacing $\xi$ by $t\xi$ proves the assertion for any fixed interaction strength $t\geq0$.
\end{proof}

The coordinatewise monotonicity of $\xi$ is used to recover the full supremum from the scalar-channel range for noncentered priors. The covariance function $\xi$ may be nonconvex. The convexity needed for the tangent inequalities comes from the Nishimori identity. In the centered spin-glass models of the main text, where joint convexity in the channel strengths is generally unavailable, the adaptive interpolation uses hierarchical concentration along its path.

\paragraph{AI use statement.}
The strategy and the scientific ideas are the authors' own. ChatGPT (OpenAI) and Claude (Anthropic) were used to revise and reorganize parts of the text and to review the arguments adversarially, which led to some improvements in the technical lemmas. The authors verified all arguments and take full responsibility for the content.

\printbibliography[]
\end{document}